\documentclass[a4paper,11pt]{amsart}
\usepackage{amsmath, amsfonts, amssymb, amsthm}
\usepackage{a4wide}
\usepackage{parskip}
\usepackage{enumitem}
\usepackage{xcolor}

\usepackage{hyperref}
\usepackage{booktabs}
\usepackage{caption}
\usepackage{siunitx}
\usepackage{tabularx}
\usepackage{graphicx}
\usepackage{adjustbox}
\usepackage{multirow}
\usepackage{bm}
\usepackage{lscape}
\usepackage{float}
\usepackage{comment}
\usepackage[noadjust]{cite}

\theoremstyle{plain}
\newtheorem{theorem}{Theorem}[section]
\newtheorem{lemma}[theorem]{Lemma}

\newtheorem{corollary}[theorem]{Corollary}

\theoremstyle{definition}
\newtheorem{definition}[theorem]{Definition}
\newtheorem{example}[theorem]{Example}

\newtheorem{remark}[theorem]{Remark}

\numberwithin{equation}{section}

\usepackage{tikz,xcolor,hyperref}

\newcommand{\Span}{\textnormal{Span}}

\newcommand{\Trqr}{\textnormal{Tr}_{q^r/q}}

\newcommand{\ars}{\textnormal{ARS}}

\newcommand{\agrs}{\textnormal{AGRS}}

\newcommand{\wt}{\textnormal{wt}}
\usepackage{tikz,xcolor,hyperref}
\begin{document}
\title{Constructions of Additive Non-RS MDS Codes via Column Twisting}
\author{Anuj Kumar Bhagat$^{1}$}
\author{{Ankit Yadav$^{2,3}$}\textsuperscript{*}}
\address{$^{\ast}$ Corresponding author: \texttt{ankityadav10102000@gmail.com}}
\address{$^1$Department of Mathematics, Indian Institute of Science Education and Research, Pune, Maharashtra, 411008, India.}
\address{$^2$Department of Mathematics, Indian Institute of Technology Delhi, Hauz Khas, New Delhi-110016, India}
\address{$^3$Department of Mathematics, Government College Ateli, Mahendragarh, Haryana-123021, India}
\email{anujkumarbhagat632@gmail.com, ankityadav10102000@gmail.com}
\subjclass{94B05}
\keywords{Additive codes, Additive Reed--Solomon codes, Twisted Reed--Solomon codes, MDS codes, Schur product.}
\begin{abstract}
    Additive codes generalize linear codes, and additive maximum distance separable (MDS) codes have received considerable attention in recent years. The construction of additive MDS codes with larger lengths is a natural problem in coding theory. In this article, we introduce two classes of additive codes by modifying the columns of generator matrices of additive Reed--Solomon (ARS) codes, which we call column-twisted additive Reed--Solomon (CT-ARS) codes. We derive necessary and sufficient conditions for these codes to be additive MDS. Furthermore, using the dimensions of Schur squares, we establish that certain subfamilies of CT-ARS codes are not monomially equivalent to any ARS or extended ARS code. Our approach allows us to construct new families of non-ARS additive MDS codes with lengths exceeding those guaranteed by existing constructions based on ARS and additive twisted Reed--Solomon codes. In particular, we establish the existence of additive MDS codes whose lengths exceed those of the corresponding ARS codes by one or two. Finally, we explicitly determine parity-check matrices for CT-ARS codes.
\end{abstract}
\maketitle
\section{Introduction}\label{Section 1}
Linear maximum distance separable (MDS) codes form an important class of linear codes in coding theory, as they attain the largest possible minimum Hamming distance for a given length and dimension. They also have close connections with finite geometry and combinatorial designs
\cite{hirschfeld1998projective,macwilliams1977theory}.
Among linear MDS codes, generalized Reed--Solomon (GRS) codes
constitute one of the most well-known and extensively studied
families \cite{Roth_2006}. The construction of linear MDS codes inequivalent to GRS codes (commonly referred to as \textit{non-GRS MDS codes}) has received considerable research attention in recent years. One of the prominent constructions of non-GRS MDS codes is that of twisted Reed--Solomon codes \cite{beelen2017twisted,beelen2022twisted}, which has led to several new constructions of non-GRS MDS codes; see, for example, \cite{abdukhalikov2026two,zhi2025new,jin2026new,li2025non,
Wu2027two,chen2023many,liu2026constructions}. More recently, the authors in \cite{liu2026column} introduced column-twisted Reed--Solomon codes as an alternative approach to constructing non-GRS MDS codes. This approach has motivated
further investigations into column-twisted codes and their
variants, leading to new families of non-GRS MDS codes
\cite{bhagat2025row,gu2026two,bhagat2026chordal}.

Additive codes generalize linear codes while retaining a useful algebraic structure that allows them to be completely described in terms of a basis. For $r\geq 2$, an additive code of length $n$ over $\mathbb{F}_{q^r}$ is an $\mathbb{F}_q$-linear subspace of $\mathbb{F}_{q^r}^{n}$. Such codes are also referred to as $\mathbb{F}_q$-linear $\mathbb{F}_{q^r}$-codes in the literature. Throughout this article, we adopt the convention that additivity refers to $\mathbb{F}_q$-linearity rather than merely closure under addition. Clearly, every $\mathbb{F}_{q^r}$-linear code is additive, but the converse need not hold. This additional flexibility allows additive codes to potentially attain parameters that cannot be achieved by linear codes over the same alphabet. Additive codes over $\mathbb{F}_4$ were introduced by Calderbank et al. \cite{Calderbank1998quantum} in the context of constructing binary quantum codes. The theory of additive codes was subsequently extended to arbitrary finite fields \cite{rains1999nonbinary,Bierbrauer2000quantum}. Huffman \cite{Huffman2013} extended the classical Singleton bound to additive codes, and additive codes attaining this bound are called additive MDS codes. In recent years, additive MDS codes have received considerable research attention, with several studies investigating their construction, structural properties, and connections with finite geometry \cite{ball2023additivemds}. For further developments in the theory of additive codes, we refer the reader to
\cite{shi2022cyclicacd,shi2023acd,guan2023,ball2025griesmer,
abdukhalikov2026equivalence,alfarano2026minimal}
and the references therein.

In \cite{sharma2024mds}, Yadav and Sharma introduced additive
generalized Reed--Solomon (AGRS) codes and extended AGRS codes
and established conditions under which these codes are additive MDS. They also investigated additive twisted Reed--Solomon (ATRS) codes with a single twist $t=1$ and an arbitrary hook $0\leq h\leq k-1$, obtaining a family of additive MDS codes inequivalent to AGRS codes. Subsequently, Ma et al. \cite{JiayuMa2026} studied ATRS codes with a single twist $t=2$ and hook $h=k-1$ and derived necessary and sufficient conditions for these codes to be additive MDS. Extending this line of research, Bhagat et al. \cite{bhagat2026new} investigated ATRS codes with a single twist $t=2$ and an arbitrary hook $0\leq h\leq k-1$, obtaining additive MDS codes with larger lengths than those achieved in \cite{JiayuMa2026} in several cases. They also studied ATRS codes with two twists $\bm{t}=(1,2)$ and hooks $\bm{h}=(0,0)$. More recently, the authors in \cite{li2026new} investigated single-twisted ATRS codes with arbitrary twist and hook parameters $t$ and $h$, respectively.

Motivated by these developments, in this article, we introduce
two classes of additive codes by modifying the columns of
generator matrices of additive Reed--Solomon (ARS) codes.
We call these codes column-twisted additive Reed--Solomon
(CT-ARS) codes and derive necessary and sufficient conditions
for them to be additive MDS. The main novelty of our work lies
in the column-twisting approach, which enables us to construct
additive MDS codes with lengths exceeding those guaranteed by
existing constructions based on full-size Frobenius orbits.
In particular, we establish the existence of additive MDS codes
whose lengths exceed those of the corresponding ARS codes by
one or two. While extended ARS codes are additive MDS only when
$k\equiv 1\pmod r$ \cite{sharma2024mds}, our constructions
attain the same length for a much wider range of dimensions.
Furthermore, using the dimensions of Schur squares, we show
that certain subfamilies of additive MDS CT-ARS codes are
not monomially equivalent to any ARS or extended ARS code.
Finally, we explicitly determine parity-check matrices for
CT-ARS codes.

The article is organized as follows. Section~\ref{Section 2}
presents the necessary preliminaries. In Section~\ref{Section 3}, we introduce CT-ARS codes obtained by twisting one column and identify several families of additive MDS codes that are not monomially equivalent to ARS codes. In Section~\ref{Section 4}, we extend this construction by twisting two columns and investigate the additive MDS property of the resulting codes and their monomial inequivalence to ARS codes. In Section~\ref{Section 5}, we explicitly determine the parity-check matrices of the CT-ARS codes considered in this article.
\section{Preliminaries}\label{Section 2}
Throughout this article, let $n$ denote a positive integer, $r\ge 2$ an integer, and $q$ a prime power. Let $\mathbb{F}_q$ be the finite field of order $q$, and let $\mathbb{F}_{q^r}$ be the field extension of $\mathbb{F}_q$ of degree $r$. The \textit{Frobenius automorphism} $\sigma_q$ of $\mathbb{F}_{q^r}$ over $\mathbb{F}_q$ is defined by $\sigma_q:\mathbb{F}_{q^r}\to\mathbb{F}_{q^r}$, $\alpha\mapsto\alpha^q$. Moreover, the Galois group of the extension $\mathbb{F}_{q^r}/\mathbb{F}_q$ is a cyclic group of order $r$ and is generated by $\sigma_q$; that is, 
\begin{equation*}
    \text{Gal}(\mathbb{F}_{q^r}/\mathbb{F}_q)=\langle \sigma_q \rangle=\{\sigma_q^j\ :\ 0\le j\le r-1 \}.
\end{equation*}
The \textit{conjugates} of an element $\alpha\in\mathbb{F}_{q^r}$ over $\mathbb{F}_q$ are the elements $\alpha,\ \sigma_q(\alpha),\ \sigma_q^2(\alpha),\ \ldots,\ \sigma_q^{r-1}(\alpha).$ These $r$ elements are not necessarily distinct. The set $[\alpha]:=\{\sigma_q^j(\alpha):0\le j\le r-1\}$ is called the \emph{conjugacy class} (or \emph{Frobenius orbit}) of $\alpha$ over $\mathbb{F}_q$. Throughout this article, we fix a subset
\begin{equation}
    \mathcal{B}_{q,r}\subseteq\mathbb{F}_{q^r}
\end{equation}
consisting of one representative from each conjugacy class of elements having exactly $r$ distinct conjugates over $\mathbb{F}_q$. It follows from \cite{lidl1997book} that
\begin{equation}
    |\mathcal{B}_{q,r}|=\frac{1}{r}\sum_{d|r} \mu(d) q^{r/d}.
\end{equation}
The \textit{trace} map $\Trqr:\mathbb{F}_{q^r}\to\mathbb{F}_q$ is defined by $\Trqr(\alpha)=\sum_{j=0}^{r-1}\sigma_q^j(\alpha)=\sum_{j=0}^{r-1}\alpha^{q^j}$ for every $\alpha\in\mathbb{F}_{q^r}$.

The set $\mathbb{F}_{q^r}^n$ is an $\mathbb{F}_q$-vector space of dimension $nr$ under componentwise addition and scalar multiplication by elements of $\mathbb{F}_q$. Throughout this article, an \emph{additive code} $\mathcal{C}$ of length $n$ over $\mathbb{F}_{q^r}$ is an $\mathbb{F}_q$-subspace of $\mathbb{F}_{q^r}^n$. The \textit{dimension} of $\mathcal{C}$, denoted by $\dim_{\mathbb{F}_q}(\mathcal{C})$, is its dimension as an $\mathbb{F}_q$-vector space. A \emph{generator matrix} of $\mathcal{C}$ is a matrix over $\mathbb{F}_{q^r}$ whose rows form an $\mathbb{F}_q$-basis of $\mathcal{C}$. The \textit{(Hamming) distance} of $\mathcal{C}$, denoted by $d(\mathcal{C})$, is defined by
\[
    d(\mathcal{C})=\min\{\wt(\bm{c}) : \bm{0}\neq \bm{c}\in \mathcal{C}\},
\]
where $\wt(\bm{c})$ denotes the Hamming weight of the vector $\bm{c}$. An additive code of length $n$, dimension $k$, and distance $d$ over $\mathbb{F}_{q^r}$ is referred to as an $(n,q^k,d)$-additive code over $\mathbb{F}_{q^r}$.

\begin{lemma}[\cite{Huffman2013}, Singleton bound for additive codes]
    Any $(n,q^k,d)$-additive code over $\mathbb{F}_{q^r}$ satisfies \
    \[
        d\le n-\left\lceil\frac{k}{r} \right\rceil+1.
    \]
\end{lemma}
An $(n,q^k,d)$-additive code over $\mathbb{F}_{q^r}$ is called an \emph{additive MDS code} if $d=n-\left\lceil\frac{k}{r}\right\rceil+1,$ and an \emph{additive almost MDS code} if $d=n-\left\lceil\frac{k}{r}\right\rceil.$

The \emph{ordinary trace inner product} on $\mathbb{F}_{q^r}^n$ is defined by
\begin{align*}
    \langle \cdot,\cdot\rangle:\mathbb{F}_{q^r}^n\times\mathbb{F}_{q^r}^n &\longrightarrow \mathbb{F}_q,\\
    \langle \bm{u},\bm{v}\rangle
    &=\sum_{i=1}^{n}\Trqr(u_i v_i),
\end{align*}
where $\bm{u}=(u_1,\dots,u_n)$, $\bm{v}=(v_1,\dots,v_n) \in\mathbb{F}_{q^r}^n$. It follows from \cite{Huffman2013} that $\langle\cdot,\cdot\rangle$ is a non-degenerate symmetric $\mathbb{F}_q$-bilinear form on $\mathbb{F}_{q^r}^n$. For an additive code $\mathcal{C}$ over $\mathbb{F}_{q^r}$, its \emph{dual code} is defined by
\begin{equation}
    \mathcal{C}^{\perp}
    :=\{\bm{v}\in\mathbb{F}_{q^r}^n :
    \langle \bm{c},\bm{v}\rangle=0
    \text{ for all }\bm{c}\in\mathcal{C}\}.
\end{equation}
It is well known that $\mathcal{C}^{\perp}$ is again an additive code over $\mathbb{F}_{q^r}$. A generator matrix of $\mathcal{C}^{\perp}$ is called a \emph{parity-check matrix} of $\mathcal{C}$. If $G$ and $H$ are respectively a generator matrix and a parity-check matrix of an additive code $\mathcal{C}$ over $\mathbb{F}_{q^r}$, then
\begin{equation}
    \Trqr(GH^{T})=O,
\end{equation}
where, for a matrix $A=(a_{ij})$ over $\mathbb{F}_{q^r}$, $\Trqr(A)$ denotes the matrix $(\Trqr(a_{ij}))$ over $\mathbb{F}_q$. Furthermore, by Proposition 2.4 of \cite{grove2002classical}, we have
\begin{equation}
    \dim_{\mathbb{F}_q}(\mathcal{C})
    +\dim_{\mathbb{F}_q}(\mathcal{C}^{\perp})
    =nr.
\end{equation}
\begin{definition}
Two additive codes $\mathcal{C}$ and $\mathcal{D}$ of length $n$ over $\mathbb{F}_{q^r}$ are said to be \emph{monomially equivalent} if there exists an $n\times n$ monomial matrix $M$ over $\mathbb{F}_{q^r}$ such that
\[
\mathcal{D}=\{\bm{c}M:\bm{c}\in\mathcal{C}\}.
\]
Otherwise, $\mathcal{C}$ and $\mathcal{D}$ are said to be \emph{monomially inequivalent}.
\end{definition}
The additive analogue of Generalized Reed--Solomon (GRS) codes was introduced in \cite{sharma2024mds}.

Let
\begin{equation}
    \mathbb{F}_q[x]_{<k}:=\{f(x)\in\mathbb{F}_q[x]:\deg f<k\}\cup\{0\}.
\end{equation}

\begin{definition}[\cite{sharma2024mds}] \label{def: agrs}
Let $n$, $k$, and $r\ge 2$ be integers satisfying $1\le k\le nr$. Let $\bm{\alpha}=(\alpha_1,\alpha_2,\dots,\alpha_n)\in\mathbb{F}_{q^r}^n\setminus\mathbb{F}_q^n$ be such that $\alpha_i\neq\alpha_j$ whenever $i\neq j$, and let $\bm{v}=(v_1,v_2,\dots,v_n)\in(\mathbb{F}_{q^r}^{*})^n.$
The \emph{additive Generalized Reed--Solomon (AGRS) code} associated with $(\bm{\alpha},\bm{v})$ is defined by
\[
\agrs_{n,k}(\bm{\alpha},\bm{v})
:=
\left\{
\bigl(v_1f(\alpha_1),v_2f(\alpha_2),\dots,v_nf(\alpha_n)\bigr)
:\,
f(x)\in\mathbb{F}_q[x]_{<k}
\right\}.
\]
\end{definition}

When $\bm{v}=\bm{1}:=(1,1,\dots,1)$, the corresponding AGRS code is called an \emph{additive Reed--Solomon (ARS) code} and is denoted by $\ars_{n,k}(\bm{\alpha})$.

The code $\agrs_{n,k}(\bm{\alpha},\bm{v})$ is an $\mathbb{F}_q$-linear code of length $n$ over $\mathbb{F}_{q^r}$ and hence an additive code over $\mathbb{F}_{q^r}$. In contrast to classical GRS codes, an AGRS code need not be an additive MDS code. Nevertheless, \cite{sharma2024mds} proved that if the entries of $\bm{\alpha}=(\alpha_1, \alpha_2, \dots, \alpha_n)$ belong to $\mathcal{B}_{q,r}$, then $\agrs_{n,k}(\bm{\alpha},\bm{v})$ is an additive MDS code over $\mathbb{F}_{q^r}$.
\begin{definition}[\cite{sharma2024mds}]
Let $n$, $r$, $\bm{\alpha}$, and $\bm{v}$ be as in Definition \ref{def: agrs}, and let $k$ be an integer satisfying $1\leq k\leq nr+1$. The \emph{extended additive Generalized Reed--Solomon (extended AGRS) code} associated with $(\bm{\alpha},\bm{v})$ is defined by
\[
\agrs_{n,k}(\bm{\alpha},\bm{v},\infty)
:=
\left\{
\bigl(v_1f(\alpha_1),v_2f(\alpha_2),\dots,v_nf(\alpha_n),f(\infty)\bigr)
:\,
f(x)\in\mathbb{F}_q[x]_{<k}
\right\},
\]
where $f(\infty)$ is the coefficient of $x^{k-1}$ in $f(x)$.
\end{definition}
The code $\agrs_{n,k}(\bm{\alpha},\bm{v},\infty)$ is an additive code of length $n+1$ over $\mathbb{F}_{q^r}$. When $\bm{v}=\bm{1}$, the corresponding extended AGRS code is called an \emph{extended ARS code} and is denoted by $\ars_{n,k}(\bm{\alpha},\infty)$.
We recall the notion of the Schur square of an additive code as follows:
\begin{definition}
Let $\mathcal{C}$ and $\mathcal{D}$ be two additive codes of
length $n$ over $\mathbb{F}_{q^r}$. Their \textit{Schur product} is the additive code defined by
\begin{equation}
    \mathcal{C}\star\mathcal{D}:=
    \Span_{\mathbb{F}_q}\{\bm{c}\star\bm{d}:
    \bm{c}\in\mathcal{C},\bm{d}\in\mathcal{D}\},
\end{equation}
where $\bm{x}\star\bm{y}:=(x_1y_1,x_2y_2,\ldots,x_ny_n)$
denotes the component-wise product of the vectors $\bm{x}=(x_1,x_2,\ldots,x_n)$ and $\bm{y}=(y_1,y_2,\ldots,y_n)$ in $\mathbb{F}_{q^r}^n$.
\end{definition}
The \textit{Schur square} of $\mathcal{C}$ is defined as
$\mathcal{C}^{\star 2}:=\mathcal{C}\star\mathcal{C}$.
\begin{lemma}\cite[Lemma 6.1]{sharma2024mds}\label{lem: equiv implies dim of schur square equal}
    If $\mathcal{C}$ and $\mathcal{D}$ are two monomially equivalent additive codes over $\mathbb{F}_{q^r}$, then $\dim_{\mathbb{F}_q}(\mathcal{C}^{\star 2})=\dim_{\mathbb{F}_q} (\mathcal{D}^{\star 2}).$
\end{lemma}
The following lemma gives the dimension of the Schur square of an additive Reed--Solomon code.
\begin{lemma}\cite[Theorem 6.1]{sharma2024mds}\label{lem: dim of schur of ars}
    Let $n$, $k$, and $r\ge 2$ be integers satisfying $1\le k\le nr$. Suppose that the entries of $\bm{\alpha}$ belong to $\mathcal{B}_{q,r}$ with $|\bm{\alpha}|=n$. Then
\[
\dim_{\mathbb{F}_q}\left( \ars_{n,k}(\bm{\alpha})^{\star 2}\right)=\min\{nr, 2k-1\}.
\]
\end{lemma}
In fact, even when the evaluation points $\alpha_i$ are not necessarily elements of $\mathcal{B}_{q,r}$, the following upper bound on the dimension of the Schur square of an additive Reed--Solomon code holds.
\begin{lemma}\label{lem: schur_ars}
    Let $\operatorname{ARS}_{n,k}(\bm{\alpha})$ be an ARS code, where the evaluation points $\alpha_i$ need not belong to $\mathcal{B}_{q,r}$. For $1\leq k\leq \lfloor \frac{nr+1}{2} \rfloor$, we have $\dim(\ars_{n,k}(\bm{\alpha})^{\star 2}) \leq 2k-1$.
\end{lemma}
\begin{lemma}\label{lem: schur_extended ars}
    Let $\ars_{n,k}(\bm{\alpha},\infty)$ be an extended ARS code, where the evaluation points $\alpha_i$ need not belong to $\mathcal{B}_{q,r}$.  For $1\leq k\leq \lfloor \frac{(n+1)r+1}{2} \rfloor$, we have $\dim(\ars_{n,k}(\bm{\alpha},\infty)^{\star 2}) \leq 2k-1$.
\end{lemma}
\begin{remark}
As in the literature, throughout this article, we assume that the evaluation points $\alpha_1,\alpha_2,\ldots,\alpha_n$ are distinct elements of $\mathcal{B}_{q,r}$. Since permuting the evaluation points yields a monomially equivalent code, their ordering is immaterial. Thus, by a slight abuse of notation, we write $\bm{\alpha}\subseteq\mathcal{B}_{q,r}$.
\end{remark}

\section{Column Twisted Additive Reed--Solomon Codes}\label{Section 3}
In this section, we introduce column-twisted additive
Reed--Solomon (CT-ARS) codes and derive necessary and sufficient conditions for these codes to be additive MDS. Using these conditions, we establish the existence of several families of additive MDS CT-ARS codes. Furthermore, by investigating the dimensions of their Schur squares, we show that certain subfamilies of these codes are not monomially equivalent to additive Reed--Solomon codes.

\begin{definition}\label{defn: CT-ARS}
Let $\bm{\alpha}=(\alpha_1,\alpha_2,\ldots,\alpha_{n-1})
\subseteq \mathcal{B}_{q,r}$, let
$\beta,\gamma\in\mathbb{F}_{q^r}^\times$ with $\beta\neq\gamma$,
and let $\eta\in\mathbb{F}_{q^r}^{\times}$. The \textit{column-twisted additive Reed--Solomon} (CT-ARS) code is defined as
\[
\mathcal{C}_{n,k}(\bm{\alpha},\beta,\gamma,\eta)
:=\left\{
(f(\alpha_1),\ldots,f(\alpha_{n-1}),f(\beta)-\eta f(\gamma)):
f\in\mathbb{F}_q[x]_{<k}
\right\}.
\]
\end{definition}
For $1\leq k\leq (n-1)r$, the evaluation map
\begin{equation}\label{eqn: evaluation map}
\mathbb{F}_q[x]_{<k}\longrightarrow \mathbb{F}_{q^r}^{n},
\quad
f\longmapsto
(f(\alpha_1),\ldots,f(\alpha_{n-1}),f(\beta)-\eta f(\gamma))
\end{equation}
is injective. Consequently, for $1\leq k\leq (n-1)r$, $\mathcal{C}_{n,k}(\bm{\alpha},\beta,\gamma,\eta)$
is an additive code of length $n$ and dimension $k$. Throughout this article, we assume that $1\leq k\leq (n-1)r$.
A generator matrix of $\mathcal{C}_{n,k}(\bm{\alpha},\beta,\gamma,\eta)$ is given by
\begin{equation}\label{eqn:generator matrix}
G=
\begin{pmatrix}
    1 & 1 & \cdots & 1 & 1-\eta \\
    \alpha_1 & \alpha_2 & \cdots & \alpha_{n-1}
    & \beta-\eta\gamma \\
    \vdots & \vdots & \cdots & \vdots & \vdots \\
    \alpha_1^{k-1} & \alpha_2^{k-1} & \cdots
    & \alpha_{n-1}^{k-1} & \beta^{k-1}-\eta\gamma^{k-1}
\end{pmatrix}.
\end{equation}
The next theorem shows that CT-ARS codes are either additive MDS or almost MDS.
\begin{theorem}\label{thm:MDS or almost MDS}
     The code $\mathcal{C}_{n,k}(\bm{\alpha}, \beta, \gamma, \eta)$ over $\mathbb{F}_{q^r}$ is either additive MDS or almost MDS.
\end{theorem}
\begin{proof}
    Suppose that
    \[
    d(\mathcal{C}_{n,k}(\bm{\alpha},\beta,\gamma,\eta)) \leq n-\left\lceil\frac{k}{r}\right\rceil-1.
    \]
     Then there exists a nonzero polynomial $f(x)\in \mathbb{F}_{q}[x]_{<k}$ such that the codeword $(f(\alpha_{1}),\dots,$ $f(\alpha_{n-1}),f(\beta)-\eta f(\gamma))$ $\in \mathcal{C}_{n,k}(\bm{\alpha},\beta,\gamma,\eta)$
    has at least $\left\lceil k/r \right\rceil+1$ zero coordinates. Consequently, there exists a subset $I\subseteq [n-1]$ with $|I|=\left\lceil k/r \right\rceil$ such that $f(\alpha_{i}) = 0$ for all $i\in I$. Since $\alpha_i\in \mathcal{B}_{q, r},$ it follows that $f(\alpha_i^{q^j})=0,$ for every $i\in I$ and $0\le j \le r-1.$ Thus, $f(x)$ has at least $k$ distinct roots, a contradiction, since $f$ is a nonzero polynomial of degree at most $k-1$. Hence, $d(\mathcal{C}_{n,k}(\bm{\alpha},\beta,\gamma,\eta))\ge  n-\left\lceil k/r \right\rceil$, and the result follows. 
\end{proof}
For each subset $I\subseteq [n-1]$, define
\begin{equation}
    g_I(x):=\prod_{i\in I}\prod_{j=0}^{r-1}
    (x-\alpha_i^{q^j})\in\mathbb{F}_q[x],
\end{equation}
with the convention that $g_{\varnothing}(x)=1$. The next theorem gives necessary and sufficient conditions for CT-ARS codes to be additive MDS.
\begin{theorem}\label{thm: additive_MDS}
The code $\mathcal{C}_{n,k}(\bm{\alpha},\beta,\gamma,\eta)$
is additive MDS if and only if
\[
g_I(\beta)h(\beta)-\eta g_I(\gamma)h(\gamma)\neq 0
\]
for every $I\subseteq[n-1]$ with $|I|=\lceil k/r\rceil-1$
and every nonzero polynomial
$h(x)\in\mathbb{F}_q[x]_{<k-r|I|}$.
\end{theorem}
\begin{proof}
    Set $m=\lceil k/r\rceil$. Suppose that \(\mathcal{C}_{n,k}(\bm{\alpha},\beta,\gamma,\eta)\) is not additive MDS. Then, by Theorem \ref{thm:MDS or almost MDS}, we have $d(\mathcal{C}_{n,k}(\bm{\alpha},\beta,\gamma,\eta)) = n-m$. Therefore, there exists a nonzero polynomial $f(x)\in \mathbb{F}_{q}[x]_{<k}$ such that the codeword $(f(\alpha_{1}),f(\alpha_{2}),\ldots,f(\alpha_{n-1}),f(\beta)-\eta f(\gamma))$ has exactly $m$ zero coordinates.
    
    Suppose that all zero coordinates are in the first $n-1$ coordinates. Then there exists a subset $I\subseteq [n-1]$ with $|I|=m$ such that $f(\alpha_{i}) = 0$ for all $i\in I$. Since $\alpha_i\in \mathcal{B}_{q, r},$ it follows that $f(\alpha_i^{q^j})=0,$ for every $i\in I$ and $0\le j \le r-1.$ Consequently, $f(x)$ has at least $k$ distinct roots, which is a contradiction since $f(x)\neq 0$ and $\deg (f(x))\leq k-1$. Therefore, $f$ has $m-1$ roots in the first $n-1$ coordinates and $f(\beta)-\eta f(\gamma)=0$. Consequently, there exists a subset $I\subseteq [n-1]$ with $|I|=m-1$ such that $f(\alpha_{i}) = 0$ for all $i\in I$, and $f(\beta)-\eta f(\gamma) = 0$. Since $\alpha_i\in \mathcal{B}_{q, r},$ $f(x)$ vanishes at $(m-1)r$ distinct points. Moreover, $g_{I}(x)\mid f(x)$. Thus, there exists a nonzero polynomial $h(x)\in \mathbb{F}_{q}[x]_{<k-|I|r}$ such that $f(x)=g_{I}(x)h(x)$. Since $f(\beta)-\eta f(\gamma)=0$, we obtain $g_{I}(\beta)h(\beta)-\eta g_{I}(\gamma)h(\gamma) = 0$.
    
Conversely, suppose that there exists a subset $I\subseteq [n-1]$ with $|I|=m-1$ and a nonzero polynomial $h(x)\in \mathbb{F}_{q}[x]_{<k-|I|r}$ such that $g_{I}(\beta)h(\beta)-\eta g_{I}(\gamma)h(\gamma) = 0$. Let $f(x)=g_{I}(x)h(x)$. Then $f$ is a nonzero polynomial of degree at most $k-1$ with $f(\alpha_{i}) = 0$ for all \( i\in I\) and \( f(\beta)-\eta f(\gamma) = 0
\). Consequently, the codeword $(f(\alpha_{1}),\dots, f(\alpha_{n-1}),f(\beta)-\eta f(\gamma))\in \mathcal{C}_{n,k}(\bm{\alpha},\beta,\gamma,\eta)$ has at least $m$ zero coordinates and hence $d(\mathcal{C}_{n,k}(\bm{\alpha},\beta,\gamma,\eta)) \le n-\left\lceil\frac{k}{r}\right\rceil$, showing that $\mathcal{C}_{n,k}(\bm{\alpha},\beta,\gamma,\eta)$ is not additive MDS.  
\end{proof}
\begin{corollary}
Let $k\leq r$. Then
$\mathcal{C}_{n,k}(\bm{\alpha},\beta,\gamma,\eta)$
is additive MDS if and only if
$f(\beta)-\eta f(\gamma)\neq 0$ for every nonzero
polynomial $f\in\mathbb{F}_q[x]_{<k}$.
 
\end{corollary}
\begin{proof}
    Since $k\le r$, we have $\left\lceil\frac{k}{r}\right\rceil=1$. The result now directly follows from Theorem~\ref{thm: additive_MDS} by taking $g_{\varnothing}(x)=1$.  
\end{proof}
\begin{theorem}\label{thm: additive_MDS_Special case 1}
Let $\beta,\gamma\in\mathbb{F}_q$ with $\beta\neq\gamma$ and $\eta\in\mathbb{F}_{q^r}\setminus\mathbb{F}_q$.
Then $\mathcal{C}_{n,k}(\bm{\alpha},\beta,\gamma,\eta)$ is additive MDS if and only if $k\equiv 1$ or $2\pmod r.$
\end{theorem}
\begin{proof}
    Suppose that $k\equiv 1$ or $2\pmod r$ and \(\mathcal{C}_{n,k}(\bm{\alpha},\beta,\gamma,\eta)\) is not additive MDS. By Theorem~\ref{thm: additive_MDS}, there exists a subset $I\subseteq [n-1]$ with $|I|=\lceil k/r\rceil-1$ and a nonzero polynomial $h(x)\in \mathbb{F}_{q}[x]_{<k-r|I|}$ such that $g_{I}(\beta)h(\beta) - \eta g_{I}(\gamma)h(\gamma) = 0.$ If $g_{I}(\gamma)h(\gamma)\ne 0$, then $\eta=g_{I}(\beta)h(\beta)/g_{I}(\gamma)h(\gamma) \in \mathbb{F}_q$, a contradiction, since  $\eta\notin \mathbb{F}_{q}$. Therefore, $g_{I}(\gamma)h(\gamma)=0$ and $g_{I}(\beta)h(\beta)= 0.$ Since $g_{I}(\beta),g_{I}(\gamma) \neq 0$, we have $h(\beta) = h(\gamma) = 0$. But $\deg h\le k-r|I|-1\le 1$, since $k\equiv 1$ or $2 \pmod r$. This is a contradiction since $\beta\neq \gamma$ and $h(\beta)=h(\gamma)=0$.

Conversely, suppose that $k \not \equiv 1$ or $2 \pmod r$. Then $k-(\lceil k/r\rceil-1)r\geq 3$. Let $h(x) = (x-\beta)(x-\gamma)$. Then $h(x)$ is a nonzero polynomial in $\mathbb{F}_{q}[x]_{<k-r(\lceil k/r \rceil-1)}$ and for every $I\subseteq [n-1]$ with $|I|=\lceil k/r \rceil-1$, we have $g_{I}(\beta)h(\beta)-\eta g_{I}(\gamma)h(\gamma)=0$. Consequently, by Theorem~\ref{thm: additive_MDS}, \(\mathcal{C}_{n,k}(\bm{\alpha},\beta,\gamma,\eta)\) is not additive MDS. 
\end{proof}
\begin{example}\label{example 1}
    Let $q=5, r=3, k=5, \beta =1,\gamma=2\in \mathbb{F}_5$. Consider the finite field $\mathbb{F}_{125}:=\mathbb{F}_5[a],$ where $a^3+3a+3=0.$ Let $\eta = a$. Then
    \begin{equation*}
        \begin{split}
            \mathcal{B}_{5, 3}:=\{a, a^{2}, a^{3}, a^{4}, a^{6}, a^{7}, a^{8}, a^{9}, a^{11}, a^{12}, a^{13}, a^{14}, a^{16}, a^{17}, a^{18}, a^{19}, a^{21}, a^{22}, a^{23}, a^{24}, a^{32}, a^{33},\\ a^{34}, a^{37}, a^{38}, a^{39}, a^{42}, a^{43}, a^{44}, a^{47}, a^{48}, a^{49}, a^{63}, a^{64}, a^{68}, a^{69}, a^{73}, a^{74}, a^{94}, a^{99}\},
        \end{split}
    \end{equation*}
    with $|\mathcal{B}_{5,3}|=40$. Using \textsc{Magma}, one verifies that the code $\mathcal{C}_{41,5}(\mathcal{B}_{5, 3}, 1, 2, a)$ is an $(41, 5^5, 40)$ additive MDS code over $\mathbb{F}_{125}$, in accordance with Theorem~\ref{thm: additive_MDS_Special case 1}. It is worth noting that, for the same values of $q$, $r$, and $k$, the authors in \cite[Example 4.3]{sharma2024mds} constructed an additive MDS code of length $40$, whereas the code constructed in this example has length $41$.
\end{example}

We generalize Theorem~\ref{thm: additive_MDS_Special case 1} as follows:
\begin{theorem}\label{thm: additive_MDS_Special case 2}
Let $l$ be a proper divisor of $r$, and let
$\beta,\gamma\in\mathbb{F}_{q^l}$ have distinct minimal polynomials of degree $l$ over $\mathbb{F}_q$. Let $\eta\in\mathbb{F}_{q^r}\setminus\mathbb{F}_{q^l}$. Then $\mathcal{C}_{n,k}(\bm{\alpha},\beta,\gamma,\eta)$
is additive MDS if and only if $k\equiv j\pmod r$ for some $j\in\{1,2,\ldots,2l\}$.
\end{theorem}
\begin{proof}
First note that for $1\leq j \leq r$, we have $k\equiv j \pmod r$ if and only if $k-(\lceil k/r\rceil-1)r = j$.
  Suppose that $k\equiv j\pmod r$ for some $j\in\{1,2,\ldots,2l\}$, and \(\mathcal{C}_{n,k}(\bm{\alpha},\beta,\gamma,\eta)\) is not additive MDS. Then $k-(\lceil k/r\rceil-1)r\leq 2l$. By Theorem~\ref{thm: additive_MDS}, there exists a subset $I\subseteq [n-1]$ with $|I|=\lceil k/r \rceil-1$ and a nonzero polynomial $h(x)\in \mathbb{F}_{q}[x]_{<k-r|I|}$ such that $g_{I}(\beta)h(\beta) - \eta g_{I}(\gamma)h(\gamma) = 0$. Since  $\eta\in \mathbb{F}_{q^r}\setminus \mathbb{F}_{q^l}$, it follows that 
\[
    g_{I}(\beta)h(\beta) = g_{I}(\gamma)h(\gamma) = 0.
\]
Since $g_{I}(\beta),g_{I}(\gamma) \neq 0$, we have $h(\beta)=h(\gamma)=0$, and hence the minimal polynomials of $\beta$ and $\gamma$ over $\mathbb{F}_q$ divide $h(x)$. Since these minimal polynomials are distinct and each has degree $l$, their product divides $h(x)$.
Consequently, $\deg h\geq 2l$, contradicting the fact that $\deg h\leq 2l-1$.

Conversely, suppose that $k\not\equiv j\pmod r$ for any $j\in\{1,2,\ldots,2l\}$. Then $k-(\lceil k/r \rceil-1)r\geq 2l+1$. Let $h(x)$ be the product of minimal polynomials of $\beta$ and $\gamma$. Then $h(x)$ is a nonzero polynomial in $\mathbb{F}_{q}[x]_{<k-(\lceil k/r\rceil-1)r}$ and for every $I\subseteq [n-1]$ with $|I|=\lceil k/r \rceil-1$, we have
\[
g_{I}(\beta)h(\beta)-\eta g_{I}(\gamma)h(\gamma) = 0.
\]
Hence, by Theorem~\ref{thm: additive_MDS}, \(\mathcal{C}_{n,k}(\bm{\alpha},\beta,\gamma,\eta)\) is not additive MDS.
\end{proof}
\begin{remark}
    Let $q>2$.
    \begin{enumerate}
    \item Taking $\bm{\alpha}$ to consist of all the elements of $\mathcal{B}_{q,r}$ and choosing $\beta,\gamma,\eta$ as in the previous theorem, we obtain additive MDS codes of length
    \[
n=1+|\mathcal{B}_{q,r}|
=1+\frac{1}{r}\sum_{d\mid r}\mu(d)q^{r/d}
\]
for every $1\leq k\leq (n-1)r$ satisfying
$k\equiv j \pmod r$ for some $j\in \{1,2,\ldots, 2l\}.$ In \cite[Corollary 4.1]{sharma2024mds}, the authors constructed additive MDS ARS codes of length $|\mathcal{B}_{q,r}|$, whereas our construction yields additive MDS codes of length $|\mathcal{B}_{q,r}|+1$. Furthermore, in \cite[Corollary 4.2]{sharma2024mds}, the authors obtained additive MDS codes of length $|\mathcal{B}_{q,r}|+1$ from extended ARS codes only when $k\equiv 1\pmod r$, whereas our construction attains the same length for a much wider range of dimensions.
\item If $r$ is even, taking $l=r/2$ in
Theorem~\ref{thm: additive_MDS_Special case 2} yields additive MDS codes $\mathcal{C}_{n,k}(\bm{\alpha},\beta,\gamma,\eta)$ for every $1\leq k\leq (n-1)r$.
\end{enumerate}
\end{remark}
\begin{example}\label{example 2}
    Let $q=4, r=4, l=2, k=7$. Let $\mathbb{F}_{4}=\mathbb{F}_{2}[b]$, where  $b^2+b+1=0$. Consider the finite field $\mathbb{F}_{256}:=\mathbb{F}_4[a],$ where $a^4+a^3+b(a^2+a+1)=0.$ Let $g$ be a primitive element of $\mathbb{F}_{256}$. Then $g^{17}$ and $g^{34}$ are primitive elements of $\mathbb{F}_{16}$ having distinct minimal polynomials of degree $2$ over $\mathbb{F}_{4}$. Let $\beta=g^{17},\gamma=g^{34}$ and $\eta = a$. Then
    \begin{equation*}
        \begin{split}
            \mathcal{B}_{4, 4}:=\{a, a^{2}, a^{3}, a^{5}, a^{6}, a^{7}, a^{9}, a^{10}, a^{11}, a^{13}, a^{14}, a^{15}, a^{18}, a^{19}, a^{21}, a^{22}, a^{23}, a^{25}, a^{26}, a^{27}, a^{29}, a^{30},\\ a^{31}, a^{35}, a^{37}, a^{38}, a^{39}, a^{41}, a^{42}, a^{43}, a^{45}, a^{46}, a^{47}, a^{53}, a^{54}, a^{55}, a^{57}, a^{58}, a^{59}, a^{61}, a^{62}, a^{63}, a^{86},\\ a^{87}, a^{90}, a^{91}, a^{94}, a^{95}, a^{103}, a^{106}, a^{107}, a^{110}, a^{111}, a^{122}, a^{123}, a^{126}, a^{127}, a^{171}, a^{175}, a^{191}\},
        \end{split}
    \end{equation*}
    with $|\mathcal{B}_{4,4}|=60$. Using \textsc{Magma}, one verifies that the code $\mathcal{C}_{61,7}(\mathcal{B}_{q, r}, \beta, \gamma, \eta)$ is an $(61, 4^7, 60)$ additive MDS code over $\mathbb{F}_{256}$, in accordance with Theorem~\ref{thm: additive_MDS_Special case 2}.
\end{example}
If we allow the evaluation points in Definition~\ref{defn: CT-ARS} to be chosen from $\mathbb{F}_{q^r}$ rather than restricting
them to $\mathcal{B}_{q,r}$, then for every $1\leq k\leq r$, we can construct an additive
MDS code of length $r|\mathcal{B}_{q,r}|+1$, as shown in the following theorem.
\begin{theorem}\label{thm:additive MDS Special case 3}
    Let $1\leq k \leq r$ and let $\alpha_{1},\alpha_{2},\ldots,\alpha_{n-1}$ be distinct elements of $\mathbb{F}_{q^r}$ having $r$ distinct conjugates over $\mathbb{F}_{q}$. Taking $\beta=\alpha_{1}$, $\gamma\in \mathbb{F}_{q}$ and $\eta = \beta - \gamma$, the code $\mathcal{C}_{n,k}(\bm{\alpha},\beta,\gamma,\eta)$ is additive MDS.
\end{theorem}
\begin{proof}
    Let $f(x)\in\mathbb{F}_q[x]_{<k}$ be a nonzero polynomial. Since the minimal polynomial of each $\alpha_i$ over $\mathbb{F}_q$ has degree $r$ and $\deg f<k\leq r$, we have $f(\alpha_i)\neq 0$ for every $1\leq i\leq n-1$. Thus, the evaluation map defined in \eqref{eqn: evaluation map} is injective, and consequently, $\mathcal{C}_{n,k}(\bm{\alpha},\beta,\gamma,\eta)$ is an additive code over $\mathbb{F}_{q^r}$ of length $n$ and dimension $k$.

    Since $k\leq r$, we have $\lceil k/r\rceil=1$. Thus, it suffices to show that $f(\beta)-\eta f(\gamma)\neq 0$. Suppose, to the contrary, that $f(\beta)-\eta f(\gamma)=0$. Define $p(x):=f(x)-(x-\gamma)f(\gamma)$. Clearly, $p(x)\in\mathbb{F}_q[x]$ and $\deg p\leq r-1$.
    Since $\eta=\beta-\gamma$, we have $p(\beta)=0$.
    As the minimal polynomial of $\beta$ over $\mathbb{F}_q$ has degree $r$, it follows that $p(x)=0$, and hence $f(x)=(x-\gamma)f(\gamma)$. Evaluating at $x=\gamma$, we obtain $f(\gamma)=0$, which implies that $f(x)=0$, a contradiction. Therefore, $f(\beta)-\eta f(\gamma)\neq 0$,
    as desired.
\end{proof}
\begin{remark}
    For $1\leq k\leq r$, taking all elements of $\mathbb{F}_{q^r}$ having $r$ distinct conjugates over $\mathbb{F}_q$ as evaluation points in \cite[Theorem~4.1(a)]{sharma2024mds} yields additive MDS codes of length $r|\mathcal{B}_{q,r}|$. In contrast, Theorem~\ref{thm:additive MDS Special case 3} establishes the existence of additive MDS codes of length $r|\mathcal{B}_{q,r}|+1$ for the same range of dimensions.
\end{remark}
To establish the inequivalence of CT-ARS codes to AGRS codes, we next derive a lower bound on the dimension of the Schur square of $\mathcal{C}_{n,k}(\bm{\alpha},\beta,\gamma,\eta)$.
\begin{theorem}\label{thm:CT-ARS-Schur-square}
For $3\leq k\leq \left\lfloor\frac{(n-1)r+1}{2}\right\rfloor$, we have $\dim_{\mathbb{F}_q}
\mathcal{C}_{n,k}(\bm{\alpha},\beta,\gamma,\eta)^{\star 2}
\geq 2k$.
\end{theorem}
\begin{proof}
Let $\bm{g}_1,\bm{g}_2,\ldots,\bm{g}_k$ be the
rows of the generator matrix $G$ given in
Equation \eqref{eqn:generator matrix}. Then $\mathcal{C}_{n,k}(\bm{\alpha},\beta,\gamma,\eta)^{\star 2}$ is the $\mathbb F_q$-linear span of $\{\bm{g}_i\star \bm{g}_j: 1\le i \le j\le k\}$. To establish the desired lower bound, we show that the set
\[
    \mathcal{D}:=\{\bm{g}_1\star\bm{g}_1,
\bm{g}_1\star\bm{g}_2,\ldots,\bm{g}_1\star\bm{g}_k\}\cup\{\bm{g}_2\star\bm{g}_k,\ldots,
\bm{g}_k\star\bm{g}_k\}
\cup\{\bm{g}_2\star\bm{g}_2\}
\]
is linearly independent over $\mathbb{F}_q$.

Suppose that there exist coefficients
$a_0,a_1,\ldots,a_{2k-1}\in\mathbb{F}_q$,
not all zero, such that
\[
\sum_{i=1}^{k}a_{i-1} \bm{g}_1\star\bm{g}_i
+\sum_{i=2}^{k}a_{k+i-2}\bm{g}_i\star\bm{g}_k
+a_{2k-1}\bm{g}_2\star\bm{g}_2
=\bm{0}.
\]
Considering the first $n-1$ coordinates, we obtain
$f(\alpha_i)=0$ for every $1\leq i\leq n-1$, where
\[
f(x)=\sum_{j=0}^{2k-2}a_jx^j+a_{2k-1}x^2.
\]
Since $f(x)\in\mathbb{F}_q[x]$ and
$\alpha_i\in\mathcal{B}_{q,r}$, it follows that
\[
f(\alpha_i^{q^j})=f(\alpha_i)^{q^j}=0,
\quad 1\leq i\leq n-1,\quad 0\leq j\leq r-1.
\]
Thus, $f(x)$ has at least $(n-1)r$ distinct roots.
Since $\deg f\leq 2k-2<(n-1)r$, we have $f(x)=0$.
Consequently,
\[
a_j=0 \quad \text{for } j\notin\{2,2k-1\},
\qquad a_2+a_{2k-1}=0.
\]
Considering the last coordinate, we obtain $a_2(1-\eta)(\beta^2-\eta\gamma^2)
+a_{2k-1}(\beta-\eta\gamma)^2=0$. Substituting $a_{2k-1}=-a_2$, we get
\[
0=a_2\big((1-\eta)(\beta^2-\eta\gamma^2)
-(\beta-\eta\gamma)^2\big)=-a_2\eta(\beta-\gamma)^2.
\]
Since $\eta\neq 0$ and $\beta\neq\gamma$, we have
$a_2=a_{2k-1}=0$, a contradiction.
Hence, $\mathcal{D}$ is linearly independent over
$\mathbb{F}_q$, and therefore $\dim_{\mathbb{F}_q}
\mathcal{C}_{n,k}(\bm{\alpha},\beta,\gamma,\eta)^{\star 2}
\geq |\mathcal{D}|=2k$. 
\end{proof}
\begin{corollary}\label{cor: schur}
    For $3\leq k\leq \left\lfloor\frac{(n-1)r+1}{2}\right\rfloor$, the code $\mathcal{C}_{n,k}(\bm{\alpha},\beta,\gamma,\eta)$ is monomially inequivalent to any ARS code or extended ARS code.
\end{corollary}
\begin{proof}
    The proof immediately follows from Theorem \ref{thm:CT-ARS-Schur-square} and Lemmas \ref{lem: schur_ars} and \ref{lem: schur_extended ars}.
\end{proof}
\begin{remark}
    By Corollary~\ref{cor: schur}, the codes constructed in Examples \ref{example 1} and \ref{example 2} are not monomially equivalent to any ARS code or extended ARS code.
\end{remark}
When $\beta,\gamma\in\mathbb{F}_q$, the following theorem shows that the lower bound obtained in Theorem~\ref{thm:CT-ARS-Schur-square} is attained.
\begin{theorem}\label{thm:CT-ARS-Schur-square-exact}
Let $\beta,\gamma\in\mathbb{F}_q$ with $\beta\neq\gamma$. For $3\leq k\leq
\left\lfloor\frac{(n-1)r+1}{2}\right\rfloor$, we have
\[
    \dim_{\mathbb{F}_q}
    \mathcal{C}_{n,k}(\bm{\alpha},\beta,\gamma,\eta)^{\star 2}
    =2k.
\]
\end{theorem}

\begin{proof}
By Theorem~\ref{thm:CT-ARS-Schur-square}, we have $\dim_{\mathbb{F}_q}
\mathcal{C}_{n,k}(\bm{\alpha},\beta,\gamma,\eta)^{\star 2}
\geq 2k.$ It remains to show that $\mathcal{D}$, as defined in the
proof of Theorem~\ref{thm:CT-ARS-Schur-square}, spans the
Schur square of
$\mathcal{C}_{n,k}(\bm{\alpha},\beta,\gamma,\eta)$.

Observe that for $1\leq i,j,s,t\leq k$ with $i+j=s+t$,
we have
\[
\bm{g}_i\star\bm{g}_j
-\bm{g}_s\star\bm{g}_t
=(0,\ldots,0,\eta\lambda),
\]
where
\[
\lambda=
\beta^{s-1}\gamma^{t-1}+\beta^{t-1}\gamma^{s-1}
-\beta^{i-1}\gamma^{j-1}-\beta^{j-1}\gamma^{i-1}
\in\mathbb{F}_q.
\]
Moreover, $\bm{g}_1\star\bm{g}_3
-\bm{g}_2\star\bm{g}_2
=(0,\ldots,0,-\eta(\beta-\gamma)^2).$
Since $(\beta-\gamma)^2\in\mathbb{F}_q^\times$, it follows that
\[
\bm{g}_i\star\bm{g}_j
-\bm{g}_s\star\bm{g}_t
=-\frac{\lambda}{(\beta-\gamma)^2}
(\bm{g}_1\star\bm{g}_3
-\bm{g}_2\star\bm{g}_2).
\]
For every $1\leq i,j\leq k$, there exists
$\bm{g}_s\star\bm{g}_t\in\mathcal{D}$
such that $i+j=s+t$. Since both
$\bm{g}_1\star\bm{g}_3$ and
$\bm{g}_2\star\bm{g}_2$ belong to $\mathcal{D}$,
we obtain $\bm{g}_i\star\bm{g}_j
\in\operatorname{span}_{\mathbb{F}_q}(\mathcal{D})$. Hence, $\mathcal{D}$ spans the Schur square of
$\mathcal{C}_{n,k}(\bm{\alpha},\beta,\gamma,\eta)$.
Consequently, $\dim_{\mathbb{F}_q}
\mathcal{C}_{n,k}(\bm{\alpha},\beta,\gamma,\eta)^{\star 2}
\leq |\mathcal{D}|=2k$. Combining the two bounds, we obtain the desired result.  
\end{proof}

\section{A Second Family of Column-Twisted Additive Reed--Solomon Codes} \label{Section 4}
In this section, we introduce a second family of column-twisted additive Reed--Solomon codes and derive necessary and sufficient conditions for these codes to be additive MDS. Using these conditions, we construct several families of additive MDS codes with larger lengths than those of the corresponding ARS codes. Furthermore, by studying the dimensions of their Schur squares, we establish the monomial inequivalence of certain subfamilies of these codes to ARS codes.
\begin{definition}
Let $\bm{\alpha}=(\alpha_1,\alpha_2,\ldots,\alpha_{n-1})
\subseteq \mathcal{B}_{q,r}$, let
$\beta,\gamma\in\mathbb{F}_{q^r}^\times$ with $\beta\neq\gamma$,
and let $\eta_{1},\eta_{2}\in\mathbb{F}_{q^r}^{\times}$ with $\eta_{1}\neq \eta_{2}$. Define
\[
\mathcal{C}_{n,k}(\bm{\alpha},\beta,\gamma,\eta_{1},\eta_{2})
:=\left\{
(f(\alpha_1),\ldots,f(\alpha_{n-1}),f(\beta)-\eta_{1} f(\gamma),f(\beta)-\eta_{2} f(\gamma)):
f\in\mathbb{F}_q[x]_{<k}
\right\}.
\]
\end{definition}
For $1\leq k\leq (n-1)r$, the evaluation map
\[
\mathbb{F}_q[x]_{<k}\longrightarrow \mathbb{F}_{q^r}^{n+1},
\quad
f\longmapsto
(f(\alpha_1),\ldots,f(\alpha_{n-1}),f(\beta)-\eta_{1} f(\gamma),f(\beta)-\eta_{2} f(\gamma))
\]
is injective. Consequently, for $1\leq k\leq (n-1)r$, $\mathcal{C}_{n,k}(\bm{\alpha},\beta,\gamma,\eta_{1},\eta_{2})$
is an additive code of length $n+1$ and dimension $k$. Throughout this article, we assume that $1\leq k\leq (n-1)r$.
A generator matrix of $\mathcal{C}_{n,k}(\bm{\alpha},\beta,\gamma,\eta_{1},\eta_{2})$ is given by
\begin{equation}\label{eqn:generator matrix 2}
G=
\begin{pmatrix}
    1 & 1 & \cdots & 1 & 1-\eta_{1} & 1-\eta_{2} \\
    \alpha_1 & \alpha_2 & \cdots & \alpha_{n-1}
    & \beta-\eta_{1}\gamma & \beta-\eta_{2}\gamma \\
    \vdots & \vdots & \cdots & \vdots & \vdots & \vdots \\
    \alpha_1^{k-1} & \alpha_2^{k-1} & \cdots
    & \alpha_{n-1}^{k-1} & \beta^{k-1}-\eta_{1}\gamma^{k-1} & \beta^{k-1}-\eta_{2}\gamma^{k-1}
\end{pmatrix}.
\end{equation}
The next theorem gives necessary and sufficient conditions for two-column-twisted additive Reed--Solomon codes to be additive MDS.
\begin{theorem}\label{thm: additive_MDS 2}
The code $\mathcal{C}_{n,k}(\bm{\alpha},\beta,\gamma,
\eta_1,\eta_2)$ is additive MDS if and only if the following
conditions hold:
\begin{enumerate}
    \item For every $I\subseteq[n-1]$ with
    $|I|=\lceil k/r\rceil-1$ and every nonzero polynomial
    $h(x)\in\mathbb{F}_q[x]_{<k-r|I|}$, we have
    \[
        g_I(\beta)h(\beta)-\eta_i g_I(\gamma)h(\gamma)
        \neq 0,\quad i=1,2.
    \]
    \item If $\lceil k/r\rceil\geq 2$, then for every
    $I\subseteq[n-1]$ with $|I|=\lceil k/r\rceil-2$
    and every nonzero polynomial
    $h(x)\in\mathbb{F}_q[x]_{<k-r|I|}$, we have
    \[
        \big(g_I(\beta)h(\beta),g_I(\gamma)h(\gamma)\big)
        \neq (0,0).
    \]
\end{enumerate}
\end{theorem}
\begin{proof}
    Set $m=\lceil k/r\rceil$ throughout. Suppose that \(\mathcal{C}_{n,k}(\bm{\alpha},\beta,\gamma,\eta_{1},\eta_{2})\) is not additive MDS. Then $d(\mathcal{C}_{n,k}(\bm{\alpha},\beta,\gamma,\eta_{1},\eta_{2})) \leq n+1-m$. Therefore, there exists a nonzero polynomial $f(x)\in \mathbb{F}_{q}[x]_{<k}$ such that the codeword $(f(\alpha_{1}),f(\alpha_{2}),\ldots,f(\alpha_{n-1}),f(\beta)-\eta_{1} f(\gamma),f(\beta)-\eta_{2} f(\gamma))$ has at least $m$ zero coordinates.
    
    Suppose that at least $m$ of the first $n-1$ coordinates of the codeword are zero. Then, by a similar argument as in the proof of Theorem~\ref{thm: additive_MDS}, we get a contradiction. This implies either $f(\beta)-\eta_{1}f(\gamma)=0$ or $f(\beta)-\eta_{2}f(\gamma)=0$. If $m=1$, then take $I=\varnothing$ and $h(x)=f(x)$ and hence the condition $(1)$ does not hold. Therefore, we may assume that $m\geq 2$. Then we have the following two cases.
    \begin{enumerate}
        \item Assume that $f(\beta)-\eta_{1}f(\gamma)=0$ and $f(\beta)-\eta_{2}f(\gamma)=0$. Then there exists a subset $I\subseteq [n-1]$ with $|I|=m-2$ such that $f(\alpha_{i}) = 0$ for all $i\in I$. Since $\alpha_i\in \mathcal{B}_{q, r},$ $f(x)$ vanishes at $(m-2)r$ distinct points. Moreover, $g_{I}(x)\mid f(x)$. Thus, there exists a nonzero polynomial $h(x)\in \mathbb{F}_{q}[x]_{<k-|I|r}$ such that $f(x)=g_{I}(x)h(x)$. Since $f(\beta)-\eta_{1} f(\gamma)=0$ and $f(\beta)-\eta_{2} f(\gamma)=0$, we obtain $g_{I}(\beta)h(\beta) = g_{I}(\gamma)h(\gamma) = 0$.
        \item Assume that exactly one of $f(\beta)-\eta_{1}f(\gamma)$ and $f(\beta)-\eta_{2}f(\gamma)$ is zero. Suppose $f(\beta)-\eta_{1}f(\gamma)=0$. Then there exists a subset $I\subseteq [n-1]$ with $|I|=m-1$ such that $f(\alpha_{i}) = 0$ for all $i\in I$. Since $\alpha_i\in \mathcal{B}_{q, r},$ $f(x)$ vanishes at $(m-1)r$ distinct points. Moreover, $g_{I}(x)\mid f(x)$. Thus, there exists a nonzero polynomial $h(x)\in \mathbb{F}_{q}[x]_{<k-|I|r}$ such that $f(x)=g_{I}(x)h(x)$. Since $f(\beta)-\eta_{1} f(\gamma)=0$, we obtain $g_{I}(\beta)h(\beta) -\eta_{1}g_{I}(\gamma)h(\gamma) = 0$.

        Similarly, if $f(\beta)-\eta_{2}f(\gamma)=0$, then there exists a nonzero polynomial $h(x)\in \mathbb{F}_{q}[x]_{<k-|I|r}$ such that  $g_{I}(\beta)h(\beta) -\eta_{2}g_{I}(\gamma)h(\gamma) = 0$.
    \end{enumerate}
Conversely, suppose that condition $(1)$ does not hold; then without loss of generality, we can assume that there exists a subset $I\subseteq [n-1]$ with $|I|=m-1$ and a nonzero polynomial $h(x)\in\mathbb{F}_{q}[x]_{<k-r|I|}$, such that $g_{I}(\beta)h(\beta)-\eta_{1}g_{I}(\gamma)h(\gamma)=0$. Let $f(x)=g_{I}(x)h(x)$. Then $f$ is a nonzero polynomial of degree at most $k-1$ with $f(\alpha_{i})=0$ for all $i\in I$ and $f(\beta)-\eta_{1}f(\gamma)=0$. Consequently, the codeword $(f(\alpha_{1}),\ldots,f(\alpha_{n-1}),f(\beta)-\eta_{1}f(\gamma),f(\beta)-\eta_{2}f(\gamma))$ has at least $m$ zero coordinates and hence $d(\mathcal{C}_{n,k}(\bm{\alpha},\beta,\gamma,\eta_{1},\eta_{2})) \leq n+1-\left\lceil\frac{k}{r}\right\rceil$, showing that $\mathcal{C}_{n,k}(\bm{\alpha},\beta,\gamma,\eta_{1},\eta_{2})$ is not additive MDS.

Now, suppose that condition $(2)$ does not hold, then there exists a subset $I\subseteq [n-1]$ with $|I|=m-2$ and a non-zero polynomial $h(x)\in\mathbb{F}_{q}[x]_{<k-r|I|}$, such that $g_{I}(\beta)h(\beta)=0$ and $g_{I}(\gamma)h(\gamma)=0$. Let $f(x)=g_{I}(x)h(x)$. Then $f$ is a nonzero polynomial of degree at most $k-1$ with $f(\alpha_{i})=0$ for all $i\in I$, $f(\beta)-\eta_{1}f(\gamma) =0$, and $f(\beta)-\eta_{2}f(\gamma)=0$. Consequently, the codeword $(f(\alpha_{1}),\ldots,f(\alpha_{n-1}),f(\beta)-\eta_{1}f(\gamma),f(\beta)-\eta_{2}f(\gamma))$ has at least $m$ zero coordinates and hence $d(\mathcal{C}_{n,k}(\bm{\alpha},\beta,\gamma,\eta_{1},\eta_{2})) \leq n+1-\left\lceil\frac{k}{r}\right\rceil$, showing that $\mathcal{C}_{n,k}(\bm{\alpha},\beta,\gamma,\eta_{1},\eta_{2})$ is not additive MDS.
\end{proof}
\begin{corollary}
Let $k\leq r$. Then
$\mathcal{C}_{n,k}(\bm{\alpha},\beta,\gamma,\eta_1,\eta_2)$
is additive MDS if and only if, for every nonzero polynomial
$f\in\mathbb{F}_q[x]_{<k}$, we have $f(\beta)-\eta_i f(\gamma)\neq 0,$ for $i=1,2.$
\end{corollary}
\begin{proof}
    Since $k\leq r$, we have $\left\lceil\frac{k}{r}\right\rceil=1$. The result now directly follows from Theorem~\ref{thm: additive_MDS 2} by taking $g_{\varnothing}(x)=1$.  
\end{proof}
\begin{theorem}\label{thm: additive_MDS_Special (double)}
   Let $k\leq r$, $l$ be a proper divisor of $r$, and let $\beta,\gamma\in \mathbb{F}_{q^l}$ have distinct minimal polynomials of degree $l$ over $\mathbb{F}_{q}$. Let $\eta_{1},\eta_{2}\in \mathbb{F}_{q^r}\setminus \mathbb{F}_{q^l}$ with $\eta_1\ne \eta_2$. Then \(\mathcal{C}_{n,k}(\bm{\alpha},\beta,\gamma,\eta_{1},\eta_{2})\) is additive MDS if and only if $k\leq 2l$.
\end{theorem}
\begin{proof}
    The proof follows along the same lines as that of Theorem~\ref{thm: additive_MDS_Special case 2}.
\end{proof}
\begin{example} \label{example 3}
    Let $q=3, r=4, l=2, k=4$. Consider the finite field $\mathbb{F}_{81}:=\mathbb{F}_3[a],$ where $a^4+2a^3+2=0.$ Let $g$ be a primitive element of $\mathbb{F}_{81}$. Then $g^{10}$ and $g^{50}$ are primitive elements of $\mathbb{F}_{9}$ having distinct minimal polynomials of degree $2$ over $\mathbb{F}_{3}$. Let $\beta=g^{10},\gamma=g^{50}$, $\eta_{1}=g$ and $\eta_{2} = g^{3}$. Then
    \begin{equation*}
        \begin{split}
            \mathcal{B}_{3, 4}:=\{a, a^{2}, a^{4}, a^{5}, a^{7}, a^{8}, a^{11}, a^{13}, a^{14}, a^{16}, a^{17}, a^{22}, a^{23}, a^{25}, a^{26}, a^{41}, a^{44}, a^{53}\},
        \end{split}
    \end{equation*}
    with $|\mathcal{B}_{3, 4}|=18$. Using \textsc{Magma}, one verifies that the code $\mathcal{C}_{n,k}(\mathcal{B}_{q, r}, \beta, \gamma, \eta_{1},\eta_{2})$ is an $(20, 3^4, 20)$ additive MDS code over $\mathbb{F}_{81}$, in accordance with Theorem~\ref{thm: additive_MDS_Special (double)}.
\end{example}
\begin{theorem}\label{thm: two_CT_ARS_odd}
Let $q$ and $r$ be odd, and let $r<k\leq 2r$.
Taking $\beta=\alpha_1$, $\gamma=-\alpha_1$,
$\eta_1=1$, and $\eta_2=-1$, the code
$\mathcal{C}_{n,k}(\bm{\alpha},\beta,\gamma,\eta_1,\eta_2)$
is additive MDS.
\end{theorem}
\begin{proof}
    First, we show that if $\alpha\in\mathbb{F}_{q^r}$ has $r$ distinct conjugates over $\mathbb{F}_q$, then $\alpha$
and $-\alpha$ have distinct minimal polynomials of degree $r$ over $\mathbb{F}_q$. Suppose, to the contrary, that $\alpha^{q^j}=-\alpha$ for some $0\leq j\leq r-1$. Then
\[
    \alpha^{q^{2j}}=(\alpha^{q^j})^{q^j}
    =-\alpha^{q^j}=\alpha,
\]
which implies that $r\mid 2j$. Since $r$ is odd, we have $r\mid j$, and hence $j=0$. Consequently, $\alpha=-\alpha$, which contradicts the fact that $q$ is odd and $\alpha\neq 0$. Thus, $\alpha$ and $-\alpha$ have distinct minimal polynomials
of degree $r$ over $\mathbb{F}_q$.

Since $r<k\leq 2r$, we have $\lceil k/r\rceil=2$.
By Theorem~\ref{thm: additive_MDS 2}, it suffices to verify the following two conditions.
    \begin{enumerate}
        \item Let $I\subseteq[n-1]$ with $|I|=1$ and let $h(x)\in\mathbb{F}_q[x]_{<k-r}$ be a nonzero polynomial. Set $f(x)=g_I(x)h(x)$ and suppose, to the contrary, that
        $f(\beta)-\eta_1 f(-\beta)=0$. Since $\eta_1=1$, the polynomial $P(x):=f(x)-f(-x)$ vanishes at both $\beta$ and $-\beta$. As $\beta$ and $-\beta$ have distinct
minimal polynomials of degree $r$ over $\mathbb{F}_q$
and $\deg P\leq 2r-1$, we obtain $P(x)=0$.
Consequently, $f(x)=f(-x)$. Since $f(\alpha_i)=0$ for
$i\in I$, we also have $f(-\alpha_i)=0$. Thus, the
product of the minimal polynomials of $\alpha_i$ and
$-\alpha_i$ divides $f(x)$, contradicting the fact that $\deg f\leq 2r-1$. Hence, $f(\beta)-\eta_1 f(-\beta)\neq 0$. Similarly, taking $P(x):=f(x)+f(-x)$, we obtain $f(\beta)-\eta_2 f(-\beta)\neq 0$.
    \item Suppose, to the contrary, that there exists a nonzero polynomial $h(x)\in\mathbb{F}_q[x]_{<k}$ such that
$h(\beta)=h(-\beta)=0$. Since $\beta$ and $-\beta$ have distinct minimal polynomials of degree $r$ over $\mathbb{F}_q$, their product divides $h(x)$. Consequently, $\deg h\geq 2r$, contradicting the fact that $\deg h\leq 2r-1$.
    \end{enumerate}
\end{proof}
\begin{remark}
Taking $\bm{\alpha}$ to consist of all elements of
$\mathcal{B}_{q,r}$ and choosing $\beta,\gamma,\eta_1,\eta_2$
as in Theorems~\ref{thm: additive_MDS_Special (double)}
and~\ref{thm: two_CT_ARS_odd}, we obtain additive MDS codes
of length
\[
n+1=2+|\mathcal{B}_{q,r}|
=2+\frac{1}{r}\sum_{d\mid r}\mu(d)q^{r/d}
\]
for the respective admissible values of $k$.
In particular, for admissible $k>r$, our constructions yield
additive MDS codes with lengths exceeding those guaranteed
by existing constructions of ARS and extended ARS codes.
\end{remark}
\begin{theorem}\label{thm:two-CT-ARS-Schur-square}
For $3\leq k\leq \left\lfloor\frac{(n-1)r+1}{2}\right\rfloor$, we have $\dim_{\mathbb{F}_q}
\mathcal{C}_{n,k}(\bm{\alpha},\beta,\gamma,\eta_{1},\eta_{2})^{\star 2}
\geq 2k$.
\end{theorem}
\begin{proof}
Let $\bm{g}_1,\bm{g}_2,\ldots,\bm{g}_k$ be the
rows of the generator matrix $G$ given in
Equation \eqref{eqn:generator matrix 2}. It suffices to show that the set
\[
    \mathcal{D}:=\{\bm{g}_1\star\bm{g}_1,
\bm{g}_1\star\bm{g}_2,\ldots,\bm{g}_1\star\bm{g}_k\}\cup\{\bm{g}_2\star\bm{g}_k,\ldots,
\bm{g}_k\star\bm{g}_k\}
\cup\{\bm{g}_2\star\bm{g}_2\}
\]
is linearly independent over $\mathbb{F}_q$.

Suppose that there exist coefficients
$a_0,a_1,\ldots,a_{2k-1}\in\mathbb{F}_q$,
not all zero, such that
\[
\sum_{i=1}^{k}a_{i-1} \bm{g}_1\star\bm{g}_i
+\sum_{i=2}^{k}a_{k+i-2}\bm{g}_i\star\bm{g}_k
+a_{2k-1}\bm{g}_2\star\bm{g}_2
=\bm{0}.
\]
Considering the first $n-1$ coordinates and arguing as in
the proof of Theorem~\ref{thm:CT-ARS-Schur-square}, we obtain
\[
a_j=0 \quad \text{for } j\notin\{2,2k-1\},
\qquad a_2+a_{2k-1}=0.
\]
Considering the last coordinate, we obtain
\[
    a_2(1-\eta_{2})(\beta^2-\eta_{2}\gamma^2)+a_{2k-1}(\beta-\eta_{2}\gamma)^2=0
\]
Substituting $a_{2k-1}=-a_2$, we get
\[
0=a_2\big((1-\eta_{2})(\beta^2-\eta_{2}\gamma^2)
-(\beta-\eta_{2}\gamma)^2\big)=-a_2\eta_{2}(\beta-\gamma)^2.
\]
Since $\eta_{2}\neq 0$ and $\beta\neq\gamma$, we have
$a_2=a_{2k-1}=0$, a contradiction.
Hence, $\mathcal{D}$ is linearly independent over
$\mathbb{F}_q$, and therefore $\dim_{\mathbb{F}_q}
\mathcal{C}_{n,k}(\bm{\alpha},\beta,\gamma,\eta_{1},\eta_{2})^{\star 2}
\geq |\mathcal{D}|=2k$. 
\end{proof}
\begin{corollary}\label{cor: schur_second_family}
    For $3\leq k\leq \left\lfloor\frac{(n-1)r+1}{2}\right\rfloor$, the code $\mathcal{C}_{n,k}(\bm{\alpha},\beta,\gamma,\eta_{1},\eta_{2})$ is monomially inequivalent to any ARS code or extended ARS code.
\end{corollary}
\begin{proof}
    The proof immediately follows from Theorem \ref{thm:two-CT-ARS-Schur-square} and Lemmas \ref{lem: schur_ars} and \ref{lem: schur_extended ars}.
\end{proof}
\begin{remark}
    By Corollary~\ref{cor: schur_second_family}, the code constructed in Example~\ref{example 3} is not monomially equivalent to any ARS code or extended ARS code.
\end{remark}
\section{Parity-Check Matrices of CT-ARS Codes} \label{Section 5}
In this section, we determine the parity-check matrices of the codes $\mathcal{C}_{n,k}(\bm{\alpha},\beta,\gamma,\eta)$ and $\mathcal{C}_{n,k}(\bm{\alpha},\beta,\gamma,\eta_{1},\eta_{2})$. We begin by fixing the following notation. 
\begin{table}[H]
\centering
\begin{tabular}{l|p{10cm}}
\hline
\textbf{Notation} & \textbf{Description} \\
\hline
$I_{m}$
& Identity matrix of order $m$. \\ \hline

$C_{i,j}(\lambda)$
& Elementary matrix obtained from $I_{m}$ by adding $\lambda$ times column $i$ to column $j$. \\
\hline
\end{tabular}
\end{table}
Throughout this section, let $N=(n-1)r$. We recall the following result from \cite{li2026new}. 
\begin{lemma}\label{lem:existence of z}
    Let 
    \[
    \mathcal{A} = \left(
    \begin{tabular}{c c c c}
         $1$ & $1$ & $\cdots$ & $1$  \\
         $\alpha_{1}$ & $\alpha_{2}$ & $\cdots$ & $\alpha_{n-1}$ \\
         $\vdots$ & $\vdots$ & $\cdots$ & $\vdots$ \\
         $\alpha_{1}^{N-2}$ & $\alpha_{2}^{N-2}$ & $\cdots$ & $\alpha_{n-1}^{N-2}$
    \end{tabular}
    \right),
    \]
    and let $\bm{z} =(z_{1},z_{2},\ldots, z_{n-1})\in (\mathbb{F}_{q^r}^{\times})^{n-1}$ with $\displaystyle z_{i}=\frac{1}{P'(\alpha_{i})}$ for every $1\leq i \leq n-1$ and
    \[
    P(x) = \prod_{i=1}^{n-1} \prod_{j=0}^{r-1}(x-\alpha_{i}^{q^j}).
    \]
   Then $\Trqr(\mathcal{A}\bm{z}^{T}) = O$, that is, $\sum\limits_{i=1}^{n-1}\Trqr(z_{i}\alpha_{i}^{m}) = 0$ for $0\leq m \leq N-2$. Moreover, $\sum\limits_{i=1}^{n-1}\Trqr(z_{i}\alpha_{i}^{N-1}) = 1$.
\end{lemma}
\subsection{Parity-Check Matrix of \texorpdfstring{$\mathcal{C}_{n,k}(\bm{\alpha},\beta,\gamma,\eta)$}{}}

Let $G$ be the generator matrix of $\mathcal{C}_{n,k}(\bm{\alpha},\beta,\gamma,\eta)$ as given in Equation \eqref{eqn:generator matrix}, and let $\{\theta_{1},\theta_{2},\ldots,\theta_{r}\}$ be an $\mathbb{F}_{q}$-basis of $\mathbb{F}_{q^r}$. Define
\[
\overline{H}=
\begin{pmatrix}
z_1\alpha_1^{N-1} & z_1\alpha_1^{N-2}
& \cdots & z_1 & 0 & \cdots & 0\\
z_2\alpha_2^{N-1} & z_2\alpha_2^{N-2}
& \cdots & z_2 & 0 & \cdots & 0\\
\vdots & \vdots & \cdots & \vdots
& \vdots & \cdots & \vdots\\
z_{n-1}\alpha_{n-1}^{N-1} &
z_{n-1}\alpha_{n-1}^{N-2}
& \cdots & z_{n-1} & 0 & \cdots & 0\\
0 & 0 & \cdots & 0 & \theta_1 & \cdots & \theta_r
\end{pmatrix}_{n\times nr}.
\]
Observe that the columns of $\overline{H}$ are linearly independent over $\mathbb{F}_q$. Then, by using Lemma \ref{lem:existence of z}, we have 

\[
W := \Trqr(G\overline{H})
=
\left(
\begin{array}{cccc|ccc|ccc}
1 & 0 & \cdots & 0 
& 0 & \cdots & 0 
& {\color{magenta}b_{0,1}} & {\color{magenta}\cdots} & {\color{magenta}b_{0,r}}\\
w_1 & 1 & \cdots & 0 
& 0 & \cdots & 0 
& {\color{magenta}b_{1,1}} & {\color{magenta}\cdots} & {\color{magenta}b_{1,r}}\\
\vdots & \vdots & \ddots & \vdots 
& \vdots & \cdots & \vdots 
& {\color{magenta}\vdots} & {\color{magenta}\cdots} & {\color{magenta}\vdots}\\
w_{k-1} & w_{k-2} & \cdots & 1 
& 0 & \cdots & 0 
& {\color{magenta}b_{k-1,1}} & {\color{magenta}\cdots} & {\color{magenta}b_{k-1,r}}
\end{array}
\right),
\]
where 
\[
    w_{j} = \sum\limits_{i=1}^{n-1}\Trqr(z_{i}\alpha_{i}^{N-1+j}), \quad 
    b_{j,t}=\Trqr(\theta_{t}(\beta^{j}-\eta\gamma^{j})),
    \]
    for $0\leq j \leq k-1$ and $1\leq t\leq r$. Note that $w_{0}=1$. 
    
    We now perform a sequence of elementary column operations to transform the magenta submatrix to the zero matrix. Define 
    \[
c_{j,t} = -b_{j,t} - \sum\limits_{u=0}^{j-1}w_{j-u}c_{u,t},
\]
for $0\leq j \leq k-1$ and $1\leq t \leq r$. First, define the following sequence of elementary column operations:
\begin{equation*}
    Q^{(1)} = \prod_{t=1}^{r} C_{1,N+t}(c_{0,t}).
\end{equation*}
Note that $c_{0,t} = -b_{0,t}$ for $1\leq t\leq r$. Then $WQ^{(1)}$ has the following form
\[
\left(
\begin{array}{cccc|ccc|ccc}
1 & 0 & \cdots & 0 
& 0 & \cdots & 0 
& 0 & \cdots & 0\\
w_1 & 1 & \cdots & 0 
& 0 & \cdots & 0 
& {\color{magenta}b_{1,1}+w_{1}c_{0,1}} & {\color{magenta}\cdots} & {\color{magenta}b_{1,r}+w_{1}c_{0,r}}\\
\vdots & \vdots & \ddots & \vdots 
& \vdots & \cdots & \vdots 
& {\color{magenta}\vdots} & {\color{magenta}\cdots} & {\color{magenta}\vdots}\\
w_{k-1} & w_{k-2} & \cdots & 1 
& 0 & \cdots & 0 
& {\color{magenta}b_{k-1,1}+w_{k-1}c_{0,1}} & {\color{magenta}\cdots} & {\color{magenta}b_{k-1,r}+w_{k-1}c_{0,r}}
\end{array}
\right).
\]
Similarly, define
\[
 Q^{(2)} = \prod_{t=1}^{r} C_{2,N+t}(c_{1,t}), \quad  Q^{(3)} = \prod_{t=1}^{r} C_{3,N+t}(c_{2,t}),\quad\cdots\quad,  Q^{(k)} = \prod_{t=1}^{r} C_{k,N+t}(c_{k-1,t}).
\]
Consequently, the matrix $W Q^{(1)}Q^{(2)}\cdots Q^{(k)}$ has the following form:
\[
\left(
\begin{array}{cccc|ccc|ccc}
1 & 0 & \cdots & 0 
& 0 & \cdots & 0 
& 0 & \cdots & 0\\
w_1 & 1 & \cdots & 0 
& 0 & \cdots & 0 
& 0 & \cdots & 0\\
\vdots & \vdots & \ddots & \vdots 
& \vdots & \cdots & \vdots 
& \vdots & \cdots & \vdots\\
w_{k-1} & w_{k-2} & \cdots & 1 
& 0 & \cdots & 0 
& 0 & \cdots & 0
\end{array}
\right).
\]
Now, applying the above sequence of elementary column operations to $\overline{H}$,
we get $H'=\overline{H}Q^{(1)}Q^{(2)}\cdots Q^{(k)}$, which is given by
\[
H'=
\begin{pmatrix}
z_1\alpha_1^{N-1} & z_1\alpha_1^{N-2}
& \cdots & z_1 & z_{1}p_{1}(\alpha_{1}) & \cdots & z_{1}p_{r}(\alpha_{1})\\
z_2\alpha_2^{N-1} & z_2\alpha_2^{N-2}
& \cdots & z_2 & z_{2}p_{1}(\alpha_{2}) & \cdots & z_{2}p_{r}(\alpha_{2})\\
\vdots & \vdots & \cdots & \vdots
& \vdots & \cdots & \vdots\\
z_{n-1}\alpha_{n-1}^{N-1} &
z_{n-1}\alpha_{n-1}^{N-2}
& \cdots & z_{n-1} & z_{n-1}p_{1}(\alpha_{n-1}) & \cdots & z_{n-1}p_{r}(\alpha_{n-1})\\
0 & 0 & \cdots & 0 & \theta_1 & \cdots & \theta_r
\end{pmatrix}_{n\times nr},
\]
where
\[
p_{t}(x) = \sum\limits_{j=0}^{k-1}c_{j,t}x^{N-1-j}\in \mathbb{F}_{q}[x],
\]
for $1\leq t\leq r$.

This leads to the following theorem.
\begin{theorem}\label{thm:parity-check}
   With the above notation, a parity-check matrix of $\mathcal{C}_{n,k}(\bm{\alpha},\beta,\gamma,\eta)$ is given by
    \[
    H=
    \begin{pmatrix}
    z_{1} & z_{2} & \cdots & z_{n-1} & 0 \\
    z_{1}\alpha_{1} & z_{2}\alpha_{2} & \cdots & z_{n-1}\alpha_{n-1} & 0 \\
    \vdots & \vdots & \cdots & \vdots & \vdots \\
    z_{1}\alpha_{1}^{N-k-1} & z_{2}\alpha_{2}^{N-k-1} & \cdots & z_{n-1}\alpha_{n-1}^{N-k-1} & 0 \\
    z_{1}p_{1}(\alpha_{1}) & z_{2}p_{1}(\alpha_{2}) & \cdots & z_{n-1}p_{1}(\alpha_{n-1}) & \theta_{1} \\
    z_{1}p_{2}(\alpha_{1}) & z_{2}p_{2}(\alpha_{2}) & \cdots & z_{n-1}p_{2}(\alpha_{n-1}) & \theta_{2} \\
    \vdots & \vdots & \cdots & \vdots & \vdots \\
    z_{1}p_{r}(\alpha_{1}) & z_{2}p_{r}(\alpha_{2}) & \cdots & z_{n-1}p_{r}(\alpha_{n-1}) & \theta_{r} \\
    \end{pmatrix}.
    \]
\end{theorem}
\begin{proof}
By the preceding discussion, we have 
\[
\Trqr(GH^{T})=O.
\]
Furthermore, since elementary column operations over \(\mathbb F_q\) preserve linear independence, the columns of $H'$ are linearly independent over $\mathbb{F}_{q}$. Consequently, the rows of $H$ are linearly independent over $\mathbb{F}_{q}$ and are $nr-k$ in number. Hence, the result follows.  
\end{proof}
\begin{example}
    Let $q=7, r=2, n=5,$ and $k=4$. Let $a$ be a root of the irreducible polynomial $x^2+6x+3$ over $\mathbb{F}_{7}$, so that $\mathbb{F}_{49} = \mathbb{F}_{7}(a)$. Let $\beta = 1, \gamma=2$, and let $\eta=a$. Define
    \[
    \bm{\alpha} := (\alpha_{1}, \alpha_{2}, \alpha_{3}, \alpha_{4}) =  (a,  a^2, a^3, a^4).
    \] 
    Then the generator matrix of $\mathcal{C}_{n,k}(\bm{\alpha}, \beta, \gamma, \eta)$ is
    \[
G=
\begin{pmatrix}
1 & 1 & 1 & 1 & 1-\eta\\
\alpha_1 & \alpha_2 & \alpha_3 & \alpha_4 
& \beta-\eta\gamma\\
\alpha_1^2 & \alpha_2^2 & \alpha_3^2 & \alpha_4^2 
& \beta^2-\eta\gamma^2\\
\alpha_1^3 & \alpha_2^3 & \alpha_3^3 & \alpha_4^3 
& \beta^3-\eta\gamma^3
\end{pmatrix}
=
\begin{pmatrix}
1 & 1 & 1 & 1 & a^{7}\\
a & a^{2} & a^{3} & a^{4} & a^{28}\\
a^{2} & a^{4} & a^{6} & 3 & a^{19}\\
a^{3} & a^{6} & a^{9} & a^{12} & a^{7}
\end{pmatrix}.
\]
By Lemma \ref{lem:existence of z}, we get $\bm{z} = (a^{31}, a^{10}, a^{5}, 3).$ Moreover, $w_1 = 2, w_2 = 4$ and $w_3 = 0$. Let $\{\theta_1,\theta_2\}$ be an $\mathbb{F}_7$-basis of $\mathbb{F}_{49}$ with $\theta_1=1$ and $\theta_2=a$. Following the procedure described above, we obtain $p_{1}(x) = 6x^7 + 2x^6 + 2x^5 + x^4$ and $p_{2}(x)= x^7 + x^6 + x^5 + 2x^4$. Applying Theorem \ref{thm:parity-check}, we obtain
\[
H=
\begin{pmatrix}
z_1 & z_2 & z_3 & z_4 & 0\\
z_1\alpha_1 & z_2\alpha_2 & z_3\alpha_3 & z_4\alpha_4 & 0\\
z_1\alpha_1^2 & z_2\alpha_2^2 & z_3\alpha_3^2 & z_4\alpha_4^2 & 0\\
z_1\alpha_1^3 & z_2\alpha_2^3 & z_3\alpha_3^3 & z_4\alpha_4^3 & 0\\
z_1p_1(\alpha_1) & z_2p_1(\alpha_2) & z_3p_1(\alpha_3) 
& z_4p_1(\alpha_4) & 1\\
z_1p_2(\alpha_1) & z_2p_2(\alpha_2) & z_3p_2(\alpha_3) 
& z_4p_2(\alpha_4) & a
\end{pmatrix}
=
\begin{pmatrix}
a^{31} & a^{10} & a^{5} & 3 & 0\\
4 & a^{12} & 3 & a^{12} & 0\\
a^{33} & a^{14} & a^{11} & 2 & 0\\
a^{34} & 2 & a^{14} & a^{20} & 0\\
a & a^{33} & 4 & a^{4} & 1\\
a^{43} & a^{41} & a^{30} & a^{29} & a
\end{pmatrix}.
\]
Moreover, $\Trqr(GH^{T})=O$ and \(\operatorname{rank}_{\mathbb{F}_{q}}(H)=6\), as verified using \textsc{Magma}, thereby showing that $H$ is the required parity-check matrix.
\end{example}
\subsection{Parity-Check Matrix of \texorpdfstring{$\mathcal{C}_{n,k}(\bm{\alpha},\beta,\gamma,\eta_{1},\eta_{2})$}{}}
Let $G$ be the generator matrix of\\ $\mathcal{C}_{n,k}(\bm{\alpha},\beta,\gamma,\eta_{1},\eta_{2})$ as in Equation \eqref{eqn:generator matrix 2} and let $\{\theta_{1},\theta_{2},\ldots,\theta_{r}\}$ be an $\mathbb{F}_{q}$-basis of $\mathbb{F}_{q^r}$. Define
\[
\overline{H}=
\begin{pmatrix}
z_1\alpha_1^{N-1} & z_1\alpha_1^{N-2}
& \cdots & z_1 & 0 & \cdots & 0 &0&\cdots&0\\
z_2\alpha_2^{N-1} & z_2\alpha_2^{N-2}
& \cdots & z_2 & 0 & \cdots & 0&0&\cdots&0\\
\vdots & \vdots & \cdots & \vdots
& \vdots & \cdots & \vdots & \vdots & \cdots & \vdots\\
z_{n-1}\alpha_{n-1}^{N-1} &
z_{n-1}\alpha_{n-1}^{N-2}
& \cdots & z_{n-1} & 0 & \cdots & 0  & 0 & \cdots & 0 \\
0 & 0 & \cdots & 0 & \theta_1 & \cdots & \theta_r  & 0 & \cdots & 0 \\
0&0&\cdots&0&0&\cdots&0&\theta_{1}&\cdots&\theta_{r} \\
\end{pmatrix}.
\]
Observe that the columns of $\overline{H}$ are linearly independent over $\mathbb{F}_q$. Then, by using Lemma \ref{lem:existence of z}, we have 
\[
\resizebox{\textwidth}{!}{$
W := \Trqr(G\overline{H})
=
\left(
\begin{array}{cccc|ccc|ccc|ccc}
1 & 0 & \cdots & 0 
& 0 & \cdots & 0 
& {\color{magenta}b_{0,1}} & {\color{magenta}\cdots} & {\color{magenta}b_{0,r}}& {\color{magenta}b'_{0,1}} & {\color{magenta}\cdots} & {\color{magenta}b'_{0,r}}\\
w_1 & 1 & \cdots & 0 
& 0 & \cdots & 0 
& {\color{magenta}b_{1,1}} & {\color{magenta}\cdots} & {\color{magenta}b_{1,r}}& {\color{magenta}b'_{1,1}} & {\color{magenta}\cdots} & {\color{magenta}b'_{1,r}}\\
\vdots & \vdots & \ddots & \vdots 
& \vdots & \cdots & \vdots 
& {\color{magenta}\vdots} & {\color{magenta}\cdots} & {\color{magenta}\vdots}& {\color{magenta}\vdots} & {\color{magenta}\cdots} & {\color{magenta}\vdots}\\
w_{k-1} & w_{k-2} & \cdots & 1 
& 0 & \cdots & 0 
& {\color{magenta}b_{k-1,1}} & {\color{magenta}\cdots} & {\color{magenta}b_{k-1,r}}& {\color{magenta}b'_{k-1,1}} & {\color{magenta}\cdots} & {\color{magenta}b'_{k-1,r}}
\end{array}
\right),
$}
\]
where 
\[
w_j = \sum_{i=1}^{n-1}\Trqr(z_i\alpha_i^{N-1+j}), \quad
b_{j,t} = \Trqr(\theta_t(\beta^j-\eta_1\gamma^j)), \quad
b'_{j,t} = \Trqr(\theta_t(\beta^j-\eta_2\gamma^j)),
\]
for $0\leq j \leq k-1$ and $1\leq t\leq r$.

We now perform a sequence of elementary column operations to transform the magenta submatrix to the zero matrix. Define 
\[
c_{j,t} = -b_{j,t} - \sum\limits_{u=0}^{j-1}w_{j-u}c_{u,t}, \quad c'_{j,t} = -b'_{j,t} - \sum\limits_{u=0}^{j-1}w_{j-u}c'_{u,t},
\]
for $0\leq j \leq k-1$ and $1\leq t \leq r$. Now, define the following sequence of elementary column operations:
\[
    Q^{(1)}=\prod_{t=1}^{r} C_{1,N+t}(c_{0,t}),\quad\cdots\quad, Q^{(k)}= \prod_{t=1}^{r} C_{k,N+t}(c_{k-1,t}),
\]
\[
    Q^{'(1)}=\prod_{t=1}^{r} C_{1,N+r+t}(c'_{0,t}),\quad\cdots\quad,Q^{'(k)}= \prod_{t=1}^{r} C_{k,N+r+t}(c'_{k-1,t}).
\]
Consequently, the matrix $W Q^{(1)}\cdots Q^{(k)}Q^{'(1)}\cdots Q^{'(k)}$ has the following form:
\[
\left(
\begin{array}{cccc|ccc|ccc|ccc}
1 & 0 & \cdots & 0 
& 0 & \cdots & 0 
& 0 & \cdots & 0& 0 & \cdots & 0\\
w_1 & 1 & \cdots & 0 
& 0 & \cdots & 0 
& 0 & \cdots & 0& 0 & \cdots & 0\\
\vdots & \vdots & \ddots & \vdots 
& \vdots & \cdots & \vdots 
& \vdots & \cdots & \vdots& \vdots & \cdots & \vdots\\
w_{k-1} & w_{k-2} & \cdots & 1 
& 0 & \cdots & 0 
& 0 & \cdots & 0 & 0 & \cdots & 0
\end{array}
\right).
\]
Now, applying the above sequence of elementary column operations to $\overline{H}$,
we get $H'=\overline{H}Q^{(1)}\cdots Q^{(k)}Q^{'(1)}\cdots Q^{'(k)}$, which is given by
\[
\resizebox{\textwidth}{!}{$
H'=
\begin{pmatrix}
z_1\alpha_1^{N-1} & z_1\alpha_1^{N-2}
& \cdots & z_1 & z_{1}p_{1}(\alpha_{1}) & \cdots & z_{1}p_{r}(\alpha_{1}) &z_{1}p'_{1}(\alpha_{1}) & \cdots & z_{1}p'_{r}(\alpha_{1})\\
z_2\alpha_2^{N-1} & z_2\alpha_2^{N-2}
& \cdots & z_2 & z_{2}p_{1}(\alpha_{2}) & \cdots & z_{2}p_{r}(\alpha_{2})& z_{2}p'_{1}(\alpha_{2}) & \cdots & z_{2}p'_{r}(\alpha_{2})\\
\vdots & \vdots & \cdots & \vdots
& \vdots & \cdots & \vdots& \vdots & \cdots & \vdots\\
z_{n-1}\alpha_{n-1}^{N-1} &
z_{n-1}\alpha_{n-1}^{N-2}
& \cdots & z_{n-1} & z_{n-1}p_{1}(\alpha_{n-1}) & \cdots & z_{n-1}p_{r}(\alpha_{n-1})& z_{n-1}p'_{1}(\alpha_{n-1}) & \cdots & z_{n-1}p'_{r}(\alpha_{n-1})\\
0 & 0 & \cdots & 0 & \theta_1 & \cdots & \theta_r & 0 & \cdots & 0 \\
0 & 0 & \cdots & 0 &0&\cdots&0& \theta_1 & \cdots & \theta_r
\end{pmatrix},
$}
\]
where
\[
p_{t}(x) = \sum\limits_{j=0}^{k-1}c_{j,t}x^{N-1-j}, \quad p'_{t}(x) = \sum\limits_{j=0}^{k-1}c'_{j,t}x^{N-1-j} \in \mathbb{F}_{q}[x]
\]
for $1\leq t\leq r$.
This leads to the following theorem.
\begin{theorem}\label{thm:parity-check 2}
   With the above notation, a parity-check matrix of $\mathcal{C}_{n,k}(\bm{\alpha},\beta,\gamma,\eta_{1},\eta_{2})$ is given by
    \[
    H=
    \begin{pmatrix}
    z_{1} & z_{2} & \cdots & z_{n-1} & 0 &0 \\
    z_{1}\alpha_{1} & z_{2}\alpha_{2} & \cdots & z_{n-1}\alpha_{n-1} & 0 & 0 \\
    \vdots & \vdots & \cdots & \vdots & \vdots &\vdots\\
    z_{1}\alpha_{1}^{N-k-1} & z_{2}\alpha_{2}^{N-k-1} & \cdots & z_{n-1}\alpha_{n-1}^{N-k-1} & 0 &0\\
    z_{1}p_{1}(\alpha_{1}) & z_{2}p_{1}(\alpha_{2}) & \cdots & z_{n-1}p_{1}(\alpha_{n-1}) & \theta_{1}&0 \\
    \vdots & \vdots & \cdots & \vdots & \vdots &\vdots\\
    z_{1}p_{r}(\alpha_{1}) & z_{2}p_{r}(\alpha_{2}) & \cdots & z_{n-1}p_{r}(\alpha_{n-1}) & \theta_{r} &0 \\
      z_{1}p'_{1}(\alpha_{1}) & z_{2}p'_{1}(\alpha_{2}) & \cdots & z_{n-1}p'_{1}(\alpha_{n-1}) & 0& \theta_{1}\\
    \vdots & \vdots & \cdots & \vdots & \vdots &\vdots\\
    z_{1}p'_{r}(\alpha_{1}) & z_{2}p'_{r}(\alpha_{2}) & \cdots & z_{n-1}p'_{r}(\alpha_{n-1}) & 0&\theta_{r} 
    \end{pmatrix}.
    \]
\end{theorem}
\begin{proof}
By the preceding discussion, we have 
\[
\Trqr(GH^{T})=O.
\]
Furthermore, the columns of $H'$ are linearly independent over $\mathbb{F}_{q}$. Consequently, the rows of $H$ are linearly independent over $\mathbb{F}_{q}$ and are $(n+1)r-k$ in number. Hence, the result follows.
 
\end{proof}
\begin{example}
    Let $q=5, r=2, n=5,$ and $k=6$. Let $a$ be a root of the irreducible polynomial $x^2+4x+2$ over $\mathbb{F}_{5}$, so that $\mathbb{F}_{25} = \mathbb{F}_{5}(a)$. Let $\beta = 1, \gamma=2$, $\eta_{1}=a$ and let $\eta_{2}=a^2$. Define
    \[
    \bm{\alpha} := (\alpha_{1}, \alpha_{2}, \alpha_{3}, \alpha_{4}) =  (a,  a^2, a^3, a^4).
    \] 
    Then the generator matrix of $\mathcal{C}_{n,k}(\bm{\alpha}, \beta, \gamma, \eta_{1},\eta_{2})$ is
    \[
G=
\begin{pmatrix}
1 & 1 & 1 & 1 & 1-\eta_{1}& 1-\eta_{2}\\
\alpha_1 & \alpha_2 & \alpha_3 & \alpha_4 
& \beta-\eta_{1}\gamma&\beta-\eta_{2}\gamma\\
\alpha_1^2 & \alpha_2^2 & \alpha_3^2 & \alpha_4^2 
& \beta^2-\eta_{1}\gamma^2& \beta^2-\eta_{2}\gamma^2\\
\alpha_1^3 & \alpha_2^3 & \alpha_3^3 & \alpha_4^3 
& \beta^3-\eta_{1}\gamma^3& \beta^3-\eta_{2}\gamma^3\\
\alpha_1^4 & \alpha_2^4 & \alpha_3^4 & \alpha_4^4 
& \beta^4-\eta_{1}\gamma^4& \beta^4-\eta_{2}\gamma^4\\
\alpha_1^5 & \alpha_2^5 & \alpha_3^5 & \alpha_4^5 
& \beta^5-\eta_{1}\gamma^5& \beta^5-\eta_{2}\gamma^5
\end{pmatrix}
=
\begin{pmatrix}
1 & 1 & 1 & 1 & a^{5} & a^{3} \\
a & a^{2} & a^{3} & a^{4} & a^{9} & a^{19} \\
a^{2} & a^{4} & 2 & a^{8} & a^{22} & a^{17} \\
a^{3} & 2 & a^{9} & 4 & a^{8} & a^{4} \\
a^{4} & a^{8} & 4 & a^{16} & a^{5} & a^{3} \\
a^{5} & a^{10} & a^{15} & a^{20} & a^{9} & a^{19}
\end{pmatrix}.
\]
By Lemma \ref{lem:existence of z}, we get $\bm{z} = (a^{3}, a^{21}, a^{9}, a^{15}).$ Moreover, $w_1 = 4, w_2 = 1,w_3=0,w_4=4$ and $w_5 = 0$. Let $\{\theta_1,\theta_2\}$ be an $\mathbb{F}_5$-basis of $\mathbb{F}_{25}$ with $\theta_1=1$ and $\theta_2=a$. Following the procedure described above, we obtain $p_{1}(x)=4x^7 + 4x^6 + 2x^5 + 4x^4$, $p_{2}(x)= x^7 + 4x^6 + x^4 + 3x^3 + 4x^2$, $p'_{1}(x)=2x^6 + 3x^5 + 2x^3 + x^2$ and $p'_{2}(x)=4x^7 + 3x^6 + 3x^5 + 4x^4 + 4x^3 + 2x^2$. Applying Theorem \ref{thm:parity-check 2}, we obtain
\[
H=
\begin{pmatrix}
z_1 & z_2 & z_3 & z_4 & 0 & 0\\
z_1\alpha_1 & z_2\alpha_2 & z_3\alpha_3 & z_4\alpha_4 & 0 & 0\\
z_1p_1(\alpha_1) & z_2p_1(\alpha_2) & z_3p_1(\alpha_3)
& z_4p_1(\alpha_4) & 1 & 0\\
z_1p_2(\alpha_1) & z_2p_2(\alpha_2) & z_3p_2(\alpha_3)
& z_4p_2(\alpha_4) & a & 0\\
z_1p'_1(\alpha_1) & z_2p'_1(\alpha_2) & z_3p'_1(\alpha_3)
& z_4p'_1(\alpha_4) & 0 & 1\\
z_1p'_2(\alpha_1) & z_2p'_2(\alpha_2) & z_3p'_2(\alpha_3)
& z_4p'_2(\alpha_4) & 0 & a
\end{pmatrix}
=
\begin{pmatrix}
a^{3} & a^{21} & a^{9} & a^{15} & 0 & 0\\
a^{4} & a^{23} & 4 & a^{19} & 0 & 0\\
2 & a^{5} & a^{3} & 2 & 1 & 0\\
a^{3} & 1 & a^{7} & a^{10} & a & 0\\
a & a^{2} & a^{14} & a^{17} & 0 & 1\\
a^{4} & a^{15} & a^{4} & a^{7} & 0 & a
\end{pmatrix}.
\]
Moreover, $\Trqr(GH^{T})=O$ and \(\operatorname{rank}_{\mathbb{F}_{q}}(H)=6\), as verified using \textsc{Magma}, thereby showing that $H$ is the required parity-check matrix.
\end{example}
\section{Conclusion}\label{Section 6}
    In this article, we have introduced two families of column-twisted additive Reed--Solomon (CT-ARS) codes and established necessary and sufficient conditions for these codes to be additive MDS. Using these conditions, we have constructed new families of additive MDS codes with lengths exceeding those guaranteed by existing constructions based on additive Reed--Solomon and additive twisted Reed--Solomon codes. Furthermore, by employing the Schur square technique, we have established the monomial inequivalence of certain subfamilies of CT-ARS codes to ARS codes. We have also explicitly determined the parity-check matrices for both families of CT-ARS codes.

    Exploring new approaches to construct additive MDS codes with even larger lengths would be worthwhile. Furthermore, investigating additive counterparts of other variants of twisted Reed--Solomon codes provides an interesting direction for future research.

\section*{Declarations}
\subsection*{Conflict of Interest}
All authors declare that they have no conflict of interest.
\subsection*{Acknowledgments}
The first author acknowledges the support of the Anusandhan National Research Foundation (ANRF) under the National Post-Doctoral Fellowship scheme, File No. PDF/2026/001259.
\bibliographystyle{amsplain}
\bibliography{ref}

\end{document}